\documentclass[10pt,twocolumn,letterpaper]{article}
\usepackage[pagenumbers]{cvpr}
\usepackage{array}
\usepackage{tabularx} 
\usepackage{booktabs}
\usepackage{amssymb} 

\usepackage{enumitem}
\usepackage{placeins} 
\usepackage{needspace}
\usepackage{tikz}
\usetikzlibrary{arrows.meta}
\newcolumntype{L}[1]{>{\raggedright\arraybackslash}p{#1}}
\newcolumntype{Y}{>{\raggedright\arraybackslash}X} 
\definecolor{cvprblue}{rgb}{0.21,0.49,0.74}

\usepackage{appendix,etoc}
\usepackage[pagebackref,breaklinks,colorlinks,allcolors=black]{hyperref}

\newcommand{\ApplyCompactBodySpacing}{%
  \setlength{\textfloatsep}{8pt plus 2pt minus 1pt}%
  \setlength{\dbltextfloatsep}{8pt plus 2pt minus 1pt}%
  \setlength{\floatsep}{7pt plus 2pt minus 1pt}%
  \setlength{\dblfloatsep}{7pt plus 2pt minus 1pt}%
  \setlength{\intextsep}{8pt plus 2pt minus 1pt}%
  \setlength{\abovedisplayskip}{4pt plus 1pt minus 1pt}%
  \setlength{\belowdisplayskip}{4pt plus 1pt minus 1pt}%
  \setlength{\abovedisplayshortskip}{2pt plus 1pt minus 1pt}%
  \setlength{\belowdisplayshortskip}{2pt plus 1pt minus 1pt}%
}
\makeatletter
\newcommand{\CompactSpacingPatchFailure}[1]{%
  \PackageError{compact_whitespace}{Unexpected CVPR #1 spacing definition}%
    {Check the template before applying the compact spacing settings.}}
\patchcmd{\@maketitle}{\vspace*{24pt}}{\vspace*{8pt}}{}
  {\CompactSpacingPatchFailure{title-to-author}}
\patchcmd{\@maketitle}{\vspace*{12pt}}{\vspace*{0pt}}{}
  {\CompactSpacingPatchFailure{title-block bottom}}
\patchcmd{\@maketitle}{\vskip .5em}{\vskip 2pt}{}
  {\CompactSpacingPatchFailure{author bottom}}
\patchcmd{\abstract}{\vspace*{12pt}}{\vspace*{5pt}}{}
  {\CompactSpacingPatchFailure{abstract heading}}
\patchcmd{\endabstract}{\vspace*{12pt}}{\vspace*{4pt}}{}
  {\CompactSpacingPatchFailure{abstract bottom}}
\patchcmd{\cvprsection}{-10pt plus -2pt minus -2pt}{-8pt plus -2pt minus -1pt}{}
  {\CompactSpacingPatchFailure{section above}}
\patchcmd{\cvprsection}{{7pt}}{{4pt}}{}
  {\CompactSpacingPatchFailure{section below}}
\patchcmd{\cvprsubsection}{-8pt plus -2pt minus -2pt}{-6pt plus -1pt minus -1pt}{}
  {\CompactSpacingPatchFailure{subsection above}}
\patchcmd{\cvprsubsection}{{5pt}}{{4pt}}{}
  {\CompactSpacingPatchFailure{subsection below}}
\patchcmd{\cvprsubsubsection}{-6pt plus -2pt minus -2pt}{-5pt plus -1pt minus -1pt}{}
  {\CompactSpacingPatchFailure{subsubsection above}}
\patchcmd{\cvprsubsubsection}{{3pt}}{{3pt}}{}
  {\CompactSpacingPatchFailure{subsubsection below}}
\makeatother

\def\confName{CVPR}
\def\confYear{2027}

\title{Benchmarking Radio-Frequency Rendering with\\Large-Scale Multi-Band Real-World Measurements}
\author{
Jiaying Du$^{1}$,
Lihao Zhang$^{1}$,
Runnan Si$^{1}$,
Siraphop Saisa-ard$^{2}$,
Anuraag Bodi$^{2,3}$, \\
Camillo Gentile$^{2}$,
Nada Golmie$^{2}$,
Haijian Sun$^{1}$,
Zhenlin An$^{1}$\\[6pt]
$^{1}$University of Georgia, Athens, GA, USA\\
$^{2}$National Institute of Standards and Technology, Gaithersburg, MD, USA\\
$^{3}$Prometheus Computing, Bethesda, MD, USA
}

\newcommand{\ArxivCombined}{}
\begin{document}

\raggedbottom
\maketitle
\ApplyCompactBodySpacing

\begingroup
\renewcommand{\thefootnote}{}
\makeatletter
\long\def\@makefntext#1{\noindent#1}
\makeatother
\begin{NoHyper}
\footnotetext{Certain commercial equipment, instruments, and software are identified in this paper to specify the experimental procedure adequately. Such identification does not imply recommendation or endorsement by the National Institute of Standards and Technology (NIST), nor does it imply that the products identified are necessarily the best available for the purpose.}
\end{NoHyper}
\endgroup

\begin{abstract}
Radio-frequency (RF) rendering is a key tool for understanding and predicting wireless signal propagation. However, existing physics-based and learned methods are difficult to compare because prior evaluations use limited datasets, heterogeneous settings, and inconsistent metrics. We present a unified, large-scale, multi-band, multimodal real-world benchmark combining a previously unpublished 28.5\,GHz collection from the National Institute of Standards and Technology (NIST) with 60.5\,GHz and 83.5\,GHz datasets. The benchmark includes RF measurements, raw red, green, and blue (RGB) images, light detection and ranging (LiDAR) scans, receiver (RX) poses, and refined three-dimensional (3D) models. We evaluate representative physics-based, neural-field, and Gaussian-based methods on spatial-spectrum and channel-property prediction, including received signal strength indicator (RSSI), with common metrics. Our results show strong sensitivity to scene, sampling density, spatial generalization, and frequency. Simple nearest-neighbor interpolation can outperform sophisticated models in some cases, while some geometry-aware methods predict local peaks closer to the dominant measured arrival direction; the benchmark can also support broader applications such as RF imaging, localization, RF-based simultaneous localization and mapping (SLAM), and sensing. A visual preview of the datasets is available at \url{https://radio-atlas.github.io/benchmark/}. 
\end{abstract}

\section{Introduction}

\begin{figure}[!t]
  \centering
  \includegraphics[width=\linewidth]{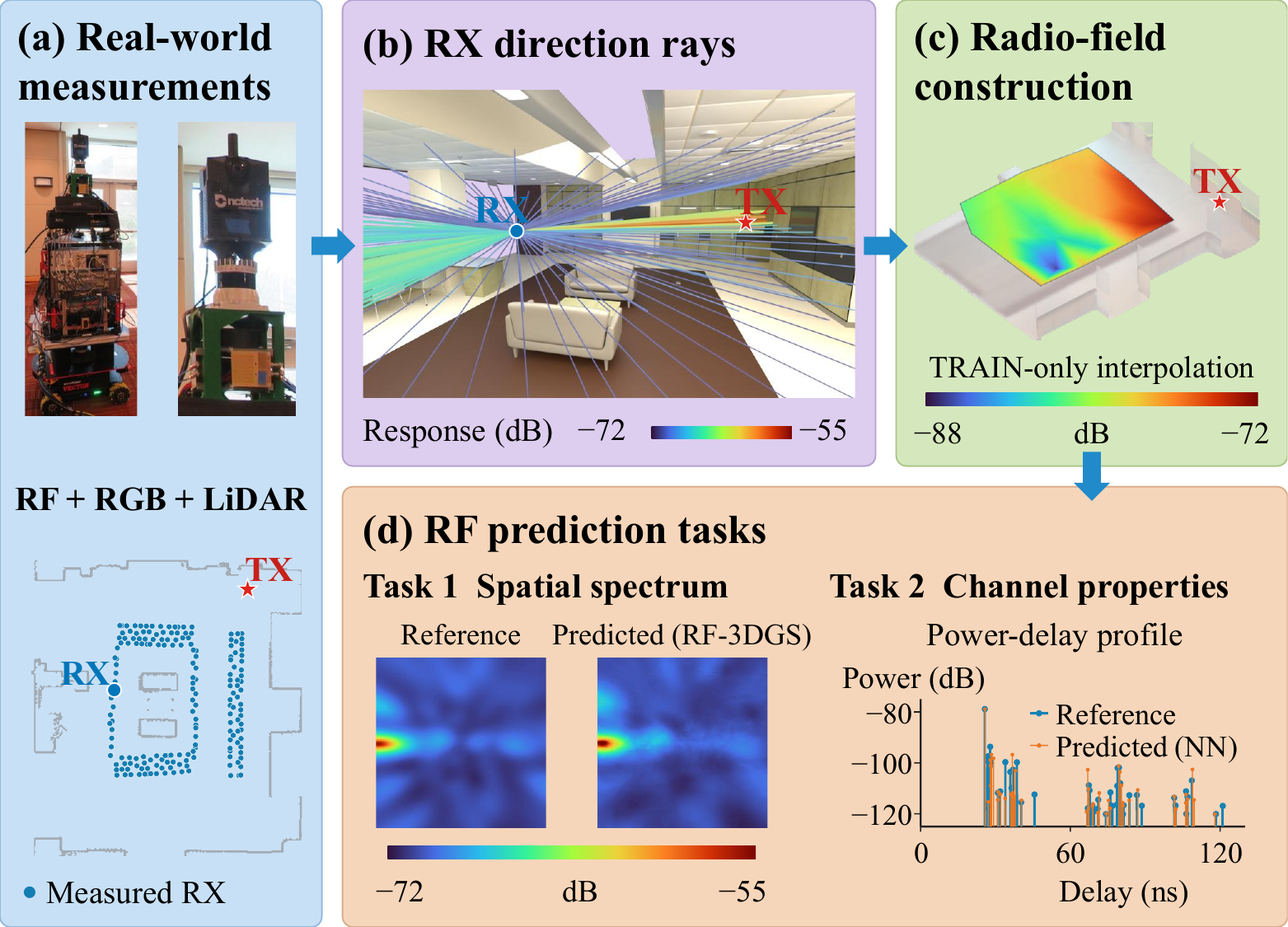}\par

  \caption{\textbf{Spatial-spectrum and channel-property prediction.} RF-3DGS denotes RF 3D Gaussian splatting; NN denotes nearest neighbor. Peak width reflects finite angular resolution.}\label{fig:rf_rendering_overview}
\end{figure}

Like visible light, radio-frequency (RF) waves interact with scene geometry and materials through reflection, scattering, and blockage. This similarity motivates adapting visual scene representations, such as Neural Radiance Fields (NeRF)~\cite{mildenhall2020nerf,wang2021ibrnet,mueller2022instant,barron2023zipnerf} and three-dimensional (3D) Gaussian splatting (3DGS)~\cite{kerbl2023gaussians,chen2024mvsplat}, to model RF propagation. However, RF signals have much longer wavelengths, leading to different material interactions, penetration, diffraction, and phase-dependent multipath effects that require RF-specific modeling. Both physics-based ray tracing (RT) and learned RF rendering aim to predict responses at unmeasured receiver (RX) locations for a given transmitter (TX), including received signal strength and \emph{spatial spectra}, which describe received power across arrival directions. Such predictions support wireless coverage planning, beam selection, and localization~\cite{alkhateeb2018beamforming,zhao2023nerf2}. Figure~\ref{fig:rf_rendering_overview} illustrates the prediction tasks.

\begin{table}[t!]
\caption{\textbf{RF data resources, receiving arrays, and scene assets.} M/S: measured/simulated RF; I/O: indoor/outdoor scenes; RX: array size or horn count. $\checkmark$: documented asset; ---: absent, unverified, or not applicable. DICHASUS: Distributed Channel Sounder by University of Stuttgart; XR: extended reality. Sample units differ across datasets.}
\label{tab:dataset_scale_comparison}
\centering\scriptsize
\setlength{\tabcolsep}{1pt}
\renewcommand{\arraystretch}{1.18}
\begin{tabular*}{\linewidth}{@{\extracolsep{\fill}}llllllll@{}}
\toprule
Resource & Band & I/O & RF & Samples & RX & RGB & Mesh \\
\midrule
NeRF$^2$~\cite{zhao2023nerf2} & 915\,MHz & 1/0 & M & 6123 & $4\!\times\!4$ & --- & --- \\
NeRF$^2$~\cite{zhao2023nerf2} & 2.4\,GHz & 1/0 & M & 6000 & $1\!\times\!1$ & --- & --- \\
DICHASUS dcxx~\cite{euchner2023dcxx} & 3.4\,GHz & 1/0 & M & 32\,133 & $4\!\times\!8$ & $\checkmark$ & $\checkmark$ \\
DICHASUS adxx~\cite{euchner2024adxx} & 3.4\,GHz & 1/0 & M & 17\,892 & $2\!\times\!8$ & $\checkmark$ & --- \\
XR~\cite{marinsek2024xrdata} & 28\,GHz & 1/0 & M & 34 & $4\!\times\!4$ & --- & --- \\
RF-3DGS~\cite{zhang2025rf3dgs} & 60\,GHz & 1/0 & S & 800 & --- & $\checkmark$ & $\checkmark$ \\
\midrule
\textbf{This benchmark} & 28.5\,GHz & 4/2 & M & 19\,987 & $8\!\times\!8$ & $\checkmark$ & $\checkmark$ \\
 & 60.5\,GHz & 2/0 & M & 9230 & 16 & $\checkmark$ & $\checkmark$ \\
 & 83.5\,GHz & 3/0 & M & 2702 & 16 & --- & --- \\
\bottomrule
\end{tabular*}
\end{table}

Existing RF prediction methods differ in how they model signal propagation and what information they require. Geometry-based approaches trace RF propagation paths using scene geometry and material properties, sometimes incorporating learned object-level interactions~\cite{hoydis2023sionna,chen2025rfscape}. Measurement-driven approaches instead learn spatially varying RF responses from observations, using either implicit neural fields~\cite{zhao2023nerf2,lu2024newrf_icml} or explicit 3D Gaussian representations~\cite{zhang2025rf3dgs,yang2025gsrf,shen2026gaigs}. Other approaches use measurements at nearby transmitter locations to generalize RF predictions to unseen transmitters~\cite{yang2026graf}. These methods consequently differ in their dependence on RF measurements, scene geometry, material information, and supported prediction targets. Such differences make it difficult to compare their reported performance across datasets and evaluation settings.

Existing RF datasets and benchmarks cover different environments and frequency bands and provide different inputs and prediction targets. These differences make direct comparisons difficult (Table~\ref{tab:dataset_scale_comparison}). \textbf{(1) Scene coverage and diversity.} Indoor measurement collections study propagation or sensing in particular rooms, facilities, and industrial settings~\cite{zhao2023nerf2,euchner2023dcxx,euchner2024adxx,marinsek2024xrdata,gentile2024contextaware}, while outdoor collections often focus on vehicular routes~\cite{deepsense6gv2v}. Simulated scenes support controlled studies but do not establish performance in measured environments~\cite{zhang2025rf3dgs}. Testing many locations in one type of environment provides limited evidence of how a method performs in other real-world scenes. \textbf{(2) Frequency coverage.} Most collections provide measurements at a single frequency band~\cite{zhao2023nerf2,euchner2023dcxx,deepsense6gv2v}. Since reflection, penetration, and blockage vary with frequency~\cite{guven2022frequency}, results from one band may not hold at another. \textbf{(3) Visual and geometric information.} Some RF datasets provide little visual or geometric information~\cite{zhao2023nerf2,marinsek2024xrdata}. Others provide images, light detection and ranging (LiDAR), or 3D models in different combinations~\cite{deepsense6gv2v,euchner2023dcxx,gentile2024contextaware}. This limits comparisons between methods that benefit from visual priors~\cite{zhang2025rf3dgs} and geometry-based ray tracing methods that require a scene model~\cite{hoydis2023sionna}. \textbf{(4) RF measurements and configurations.} Available observations range from scalar received power~\cite{zhao2023nerf2} to complex channel-state information (CSI)~\cite{euchner2023dcxx} and power measured over predefined beams~\cite{deepsense6gv2v}, with different antenna configurations. Different RF data formats support different prediction targets and metrics. As a result, reported errors are difficult to compare across studies. Together, these limitations motivate a real-world benchmark with common prediction tasks, documented inputs, and consistent evaluation settings.



To address these gaps, we first build a large-scale, multi-band, multimodal real-world RF benchmark combining a previously unpublished 28.5\,GHz collection from NIST with 60.5\,GHz and 83.5\,GHz datasets~\cite{sun2018lobby,gentile2016hotspot,senic2017eband}. NIST developed the measurement platforms, conducted the measurement campaigns, and generated the original datasets. The University of Georgia led the development of the RF rendering benchmark and its experimental evaluation in collaboration with NIST. These bands cover representative wireless communication and sensing systems, including fifth-generation (5G) New Radio (NR)~\cite{etsi2023nrfr2,xing2019indoor}, 60\,GHz Wi-Fi/WiGig~\cite{ieee2012ad,iturp6762022,jun2020penetration60}, and high-capacity wireless backhaul~\cite{fcc2024eband,senic2017eband}, while exhibiting different propagation characteristics across frequencies. The benchmark covers six diverse indoor and outdoor environments, ranging from open and corridor-like spaces to equipment-dense and vegetated scenes, enabling evaluation under different propagation complexities. It further combines large antenna arrays with multimodal observations, including red, green, and blue (RGB) images, LiDAR scans, RX poses, and 3D scene models, providing high-resolution RF spatial measurements and rich scene context. In particular, the NIST 28.5\,GHz collection provides synchronized complex channel responses from all elements of four physical $8\times8$ RX arrays, preserving detailed spatial and phase information beyond scalar power or extracted multipath components (MPCs). Through band-specific post-processing, we further construct spatial-spectrum and channel-property targets for consistent downstream evaluation. These measurements support RF propagation modeling as well as broader communication and sensing applications such as RF imaging, localization, and RF-based simultaneous localization and mapping (SLAM).

Using this benchmark, we further systematically evaluate three major families of RF propagation models: physics-based ray tracing, implicit neural fields, and Gaussian-based representations. We design two complementary prediction tasks: (1) \textbf{spatial-spectrum prediction}, which reconstructs the directional distribution of received RF energy (i.e., RF images), and (2) \textbf{channel-property prediction}, which predicts communication-relevant statistics including received signal strength indicator (RSSI), root-mean-square delay spread (RMS-DS), angular spread (AS), and K-factor (KF). We define a peak correspondence metric to complement measures of full-spectrum reconstruction. We summarize our contributions as follows:
\begin{itemize}[leftmargin=*,itemsep=2pt,topsep=3pt]
\item We present a large-scale, multi-band, multimodal real-world RF propagation modeling benchmark spanning 28.5\,GHz, 60.5\,GHz, and 83.5\,GHz, with RF measurements and complementary visual and geometric scene information. 
\item We establish a unified evaluation of physics-based ray tracing, implicit neural fields, and Gaussian-based RF rendering through spatial-spectrum and channel-property prediction, together with RF-oriented metrics for spectrum fidelity and propagation accuracy.
\item We reveal distinct strengths and limitations of existing RF representations across scenes, frequency bands, spatial generalization settings, and RF sampling densities, identifying directions toward more accurate, generalizable, and data-efficient RF propagation models.
\end{itemize}


\section{Related Work}
\label{sec:related_work}

\noindent\textbf{RF Rendering Methods.}
\textit{(1) Physics-based ray tracing and hybrid methods.}
Physics-based methods model RF propagation through interactions with scene geometry and electromagnetic materials. Differentiable frameworks such as Sionna RT~\cite{hoydis2023sionna,hoydis2023calibration} enable measurement-based calibration of material and propagation parameters, while the RF digital twin (RFDT) method~\cite{chen2026rfdt} further advances physically accurate differentiable inverse rendering. Hybrid approaches incorporate learned object-level interactions or visual priors to improve propagation modeling and calibration~\cite{chen2025rfscape,an2026taming}. These methods retain physically interpretable propagation paths but depend on scene geometry and material modeling.
\textit{(2) Implicit neural RF fields.}
NeRF-inspired methods learn continuous RF representations from measurements to predict spatial spectra and wireless channels at unseen locations~\cite{zhao2023nerf2,lu2024newrf_icml}. RFCanvas~\cite{chen2024rfcanvas} integrates visual priors and sparse RF measurements into a learnable RF field, while recent approaches explore generalization across transmitter configurations~\cite{yang2026graf}. These methods offer flexible spatial modeling but often require scene-specific training and RF supervision.
\textit{(3) Gaussian-based RF representations.}
Gaussian-based approaches represent RF fields using spatial primitives with learnable radio attributes for efficient differentiable rendering~\cite{wen2025wrfgs,yang2025gsrf,shen2026gaigs}. They differ in power or complex-signal modeling, geometry optimization, and visual-prior integration. RF 3DGS (RF-3DGS)~\cite{zhang2025rf3dgs} leverages RGB-reconstructed geometry to guide RF learning. Their performance depends on representation design and measurement coverage.
\textit{(4) Convolutional neural network (CNN)-based radio-map prediction.}
CNN-based approaches predict path-loss or received-power maps from building layouts, transmitter locations, or sparse RF observations~\cite{levie2021radiounet,lee2023pmnet,chaves2023deeprem}. These methods primarily target scalar radio maps rather than directional spectra or detailed multipath properties.

\noindent\textbf{RF Datasets and Prior Uses.}
\textit{(1) Real-world RF measurements.}
Existing measurement campaigns characterize propagation across different environments and frequency bands~\cite{gentile2016hotspot,senic2017eband,sun2018lobby,euchner2023dcxx,euchner2024adxx,deepsense6gv2v}. Some provide paired visual and geometric information~\cite{gentile2024contextaware}, supporting scene reconstruction, multipath-to-object association, and wireless digital twins~\cite{bodi2024segmentation,mi2024measurement,bodi2025digitaltwin}. However, differences in RF measurements, scene assets, and configurations limit direct comparisons across prediction methods.
\textit{(2) RF representations and benchmarking.}
Prior studies investigate neural radar representations~\cite{huang2024dart,zhang2026rf4d}, multimodal RF datasets~\cite{blandino2026semantic}, and spatial-spectrum prediction on simulated environments~\cite{huang2026map2aps}. Visual reconstruction methods provide potential scene priors~\cite{wang2024dust3r,chen2024mvsplat}, while RF rendering studies often evaluate individual representations~\cite{zhang2025rf3dgs}. Systematic comparisons of physics-based and learned RF rendering methods across diverse real-world datasets remain limited. Our benchmark evaluates spatial-spectrum and channel-property prediction at common test locations with shared metrics.

\section{RF Rendering and Channel Prediction}

\begin{figure}[!t]
\centering
\includegraphics[width=\linewidth]{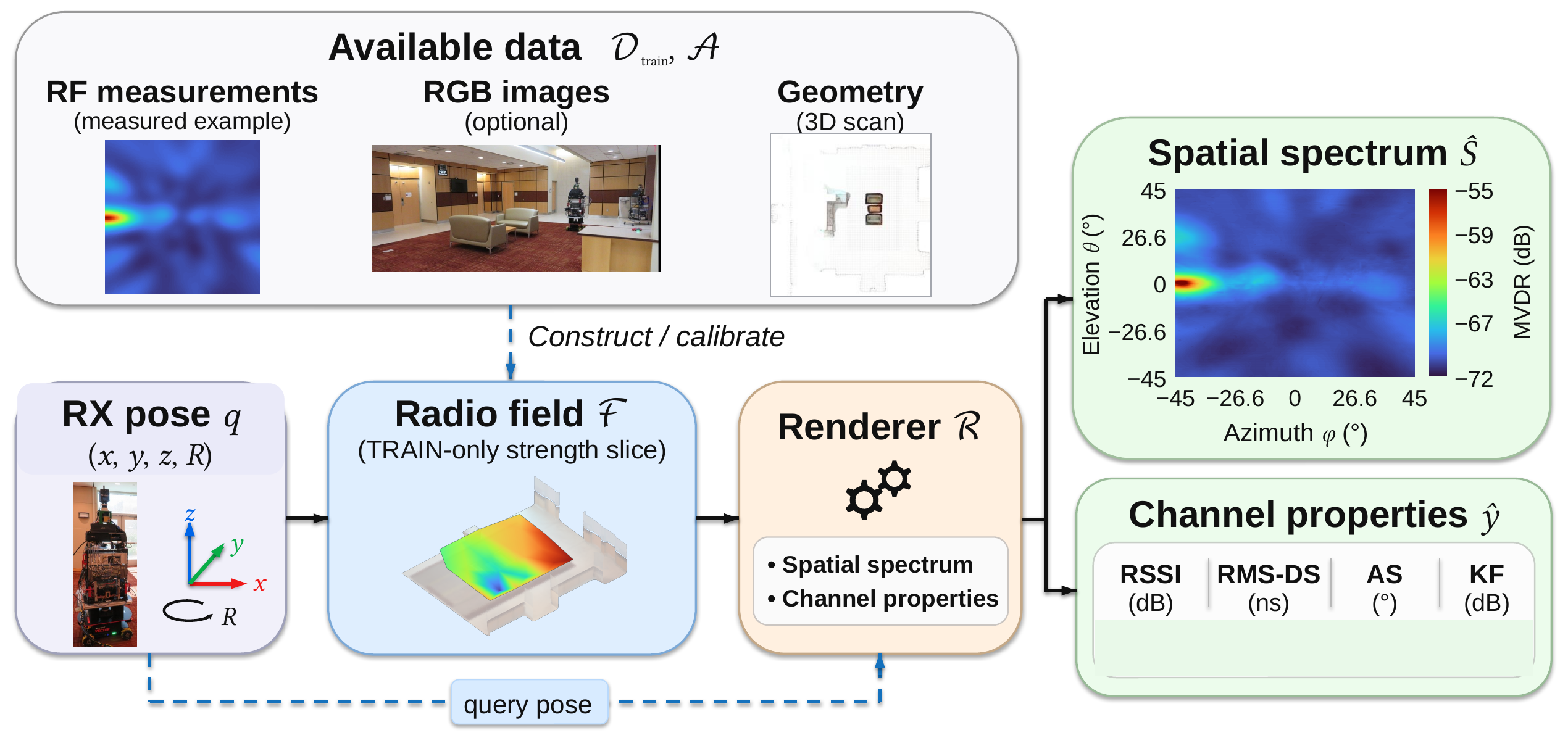}\par
\caption{\textbf{Constructing and querying an RF field.} The spatial-spectrum illustration shows one RX board.}
\label{fig:rf_pipeline}
\end{figure}

RF rendering predicts wireless responses at unmeasured RX locations by constructing an RF representation from sparse measurements and optional scene priors. In this section, we formalize this prediction problem and introduce the RF representations evaluated in our benchmark (Fig.~\ref{fig:rf_pipeline}).

\subsection{Problem Definition}
\label{sec:problem_definition}

An RF signal can arrive at an RX through multiple propagation paths, each with its own direction, delay, and received power. With an antenna array, the amplitude and phase differences across antenna elements provide directional information. Minimum variance distortionless response (MVDR) beamforming~\cite{capon1969spectrum} estimates received power across arrival directions from the antenna-array responses, producing a two-dimensional directional power map (RF image). Based on these received signals, we consider two prediction tasks.

\noindent\textit{(1) Spatial-spectrum prediction.}
The target is an RF image where each pixel represents the estimated received power from a particular azimuth and elevation direction. The spatial spectrum therefore visualizes how RF energy arrives at the RX from different directions and can support applications such as RF imaging, localization, and beamforming.

\noindent\textit{(2) Channel-property prediction.}
We also predict properties derived from the received signal that summarize its propagation characteristics. For example, RSSI measures overall received power, RMS-DS characterizes the spread of arrival delays, and AS characterizes the spread of arrival directions.

RF rendering aims to predict these responses at RX locations where no RF measurement is available. Each experiment fixes the scene, frequency, TX pose, and RX aperture. Let $\mathcal D_{\mathrm{train}}=\{(\boldsymbol{q}_i,y_i)\}_{i=1}^{N}$ denote RF observations collected at training RX poses $\boldsymbol{q}_i=(\boldsymbol{x}_i,R_i)$, where $\boldsymbol{x}_i$ and $R_i$ represent RX position and orientation, respectively, in the scene coordinate frame. The identity rotation corresponds to alignment of the local RX coordinate axes with the scene coordinate axes. Optional scene inputs $\mathcal A$ include RGB observations, geometry, and material priors. These observations and priors are used to construct a scene-specific RF representation, which is queried at an unseen RX pose $\boldsymbol{q}_*$ to predict either its spatial spectrum or a supported channel property.



\subsection{RF Rendering}
\label{sec:model_adaptations}

Existing RF rendering methods follow the common pipeline (Fig.~\ref{fig:rf_pipeline}). Their key difference lies in \emph{how the RF field is represented}. We group the methods into three families:

\noindent\textbf{(1) Differentiable RF Ray Tracing.}
Differentiable ray tracing represents the RF field using explicit scene geometry and learnable RF material properties. Each surface is parameterized by properties such as permittivity, conductivity, and scattering coefficients, which determine how RF signals interact with the environment. Representative systems (e.g., Sionna RT~\cite{hoydis2023sionna} and WiNeRT~\cite{orekondy2023winert}) trace propagation paths through the scene to compute their delays, directions, and complex gains. Because the rendering process is differentiable, the RF material representation can be optimized from measured RF responses through backpropagation.

\noindent\textbf{(2) Implicit Neural Fields.}
Implicit methods (neural RF radiance fields (NeRF$^2$)~\cite{zhao2023nerf2} and neural wireless radiation fields (NeWRF)~\cite{lu2024newrf_icml}) conceptually voxelize the 3D space and represent the RF state at each spatial location with a continuous neural function. When illuminated by the TX, each sampled voxel acts as an effective RF source whose state is characterized by direction-dependent radiance-like contributions and attenuation or density. RF responses are rendered by sampling these voxels along candidate rays and accumulating their contributions. The field is learned directly from RF measurements without explicitly constraining signals to physical reflection paths.

\noindent\textbf{(3) Explicit Gaussian Fields.}
Gaussian-based methods (e.g., RF-3DGS~\cite{zhang2025rf3dgs}, complex-valued Gaussian splatting for RF synthesis (GSRF)~\cite{yang2025gsrf}) represent the RF field using a set of 3D Gaussian primitives. Each Gaussian stores its spatial position and shape together with direction-dependent RF attributes that characterize RF contributions and signal attenuation or blockage. For a query RX, these Gaussians are projected onto arrival directions and their contributions are differentiably accumulated to render the RF response. The RF attributes and Gaussian geometry can be optimized from RF measurements.

\begin{figure}[!t]
  \centering
  \includegraphics[width=\linewidth]{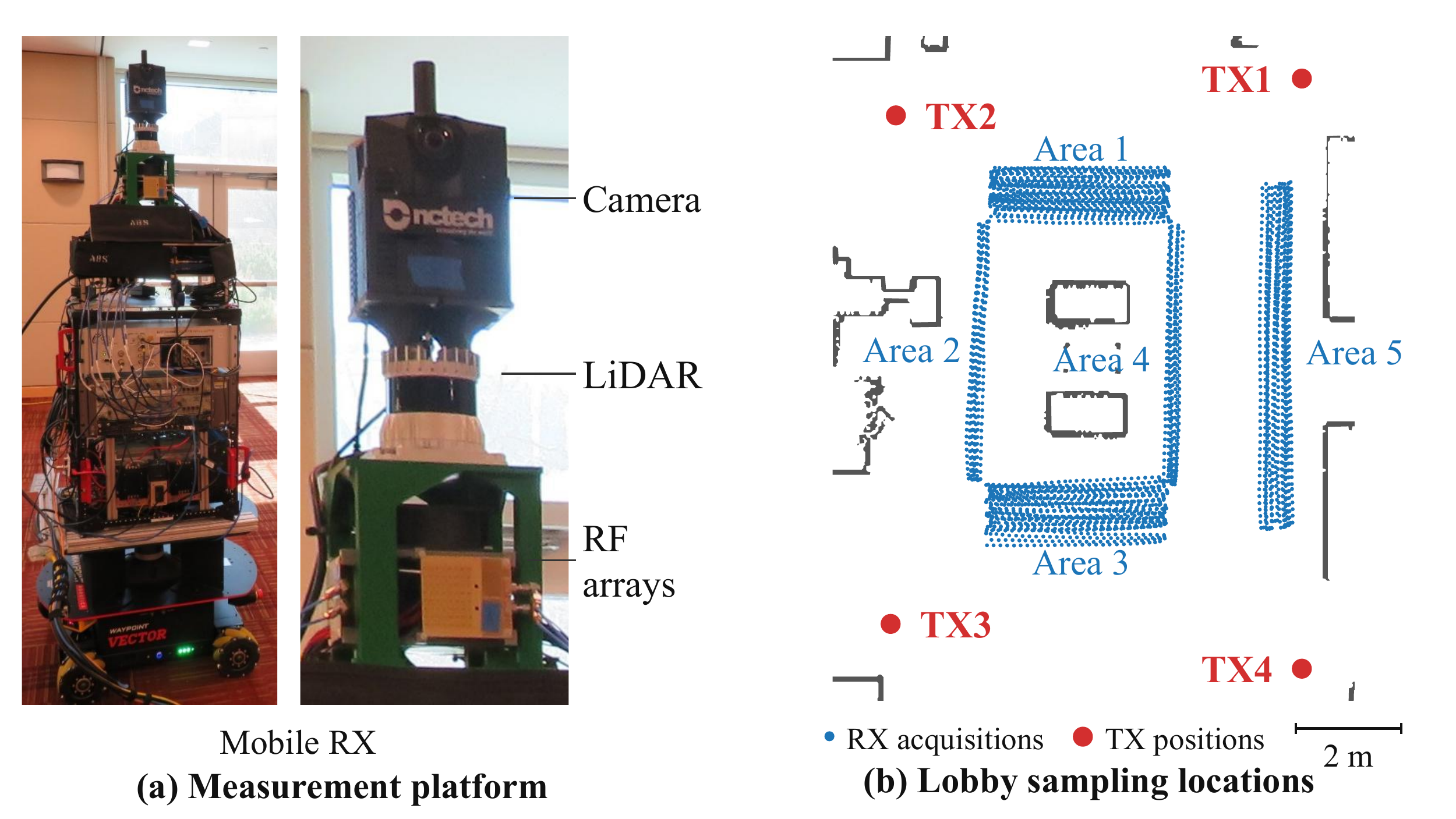}\par
  \caption{\textbf{RF measurement platform and sampling layout for Lobby.}}

  \label{fig:hardware_platform}
\end{figure}

\section{Dataset Construction}

To evaluate the RF rendering methods above, we construct a unified, large-scale real-world benchmark spanning 28.5\,GHz, 60.5\,GHz, and 83.5\,GHz. It covers diverse indoor and outdoor environments and provides high-resolution directional and temporal RF measurements for spatial-spectrum and channel-property prediction.

\subsection{RF Measurements and Scene Coverage}
\label{sec:dataset_contents}

\noindent\textbf{RF Measurements.}
At 28.5\,GHz, the channel sounder developed by NIST uses four outward-facing dual-polarized $8\times8$ phased-array antenna boards at the RX (Fig.~\ref{fig:hardware_platform}), providing 64 antenna elements per viewing direction~\cite{caudill2021sounder,gentile2024contextaware}. This large antenna array provides high spatial resolution, enabling fine-grained separation of signals arriving from different directions and high-fidelity spatial-spectrum construction. The sounder also records complex channel impulse responses across antenna elements and delay bins with approximately 0.5\,ns delay resolution, allowing fine-grained characterization of multipath propagation.

At 60.5\,GHz and 83.5\,GHz, the measurements use switched arrays of 16 highly directional horn antennas~\cite{sun2018lobby,gentile2016hotspot}. The large directional arrays provide fine angular resolution for resolving different arrival directions, while the sounders achieve approximately 0.5\,ns and 1\,ns delay resolution, respectively~\cite{sun2018lobby,senic2017eband}. Together, these measurements provide high-resolution observations of both the spatial and temporal structures of RF propagation.

\begin{figure*}[!t]
  \centering
  \includegraphics[width=\textwidth]{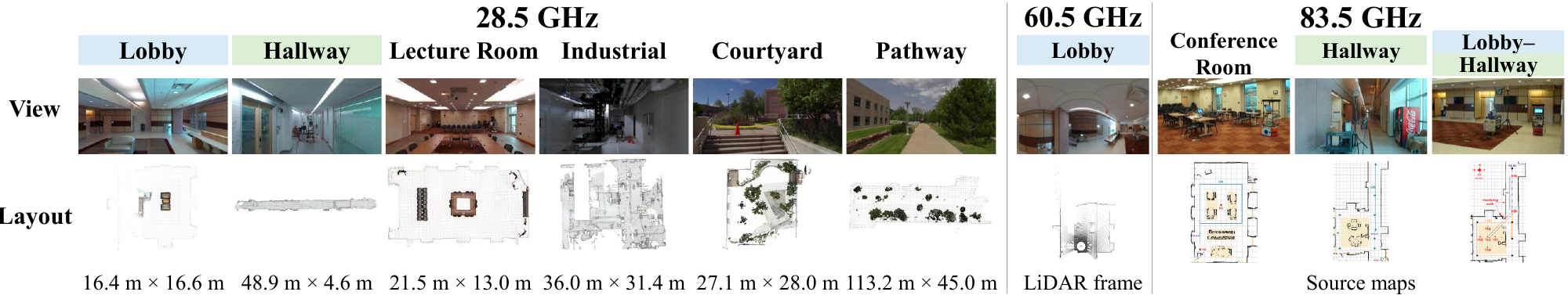}
  \caption{\textbf{Multi-band scene coverage.} Blue and green headers mark shared Lobby and Hallway sites. The 60.5\,GHz example shows Lobby. Panels are independently scaled.}
  \label{fig:dataset_scene_overview}
\end{figure*}

\noindent\textbf{Scene Diversity.}
The NIST 28.5\,GHz measurement campaign in Boulder, Colorado, covers six environments with substantially different geometries and spatial scales (Fig.~\ref{fig:dataset_scene_overview}), with scene footprints ranging from approximately 225\,m$^2$ to 5094\,m$^2$. \textit{(1) Indoor scenes.} The four indoor environments range from open spaces and narrow corridors to furniture-dense and highly reflective industrial settings. \textit{(2) Outdoor scenes.} The two outdoor environments cover much larger areas with buildings, open spaces, walls, and vegetation. These variations in scale and structure create diverse reflection, scattering, blockage, and multipath conditions for evaluating RF rendering methods. Table~\ref{tab:dataset_scale_comparison} counts 28.5\,GHz records with nonempty MPC catalogs and raw pairs at 60.5\,GHz and 83.5\,GHz. Of 9230 raw 60.5\,GHz pairs, 9217 are eligible. Reported 60.5\,GHz experiments use the 1084-record Lobby Case1 subset. The 83.5\,GHz collection lacks native paired RGB and mesh assets; matched Lobby experiments reuse registered 60.5\,GHz scene priors.

\noindent\textbf{Multimodal Sensing and Sampling.}
At 28.5\,GHz, NIST densely sampled RX locations along trajectories throughout the six scenes while simultaneously collecting RF and scene observations. The sensing platform includes panoramic RGB imaging and a 128-line LiDAR sensor, providing visual observations, dense 3D geometry, and accurately registered RX poses alongside each RF measurement. These synchronized multimodal observations support geometry- and vision-assisted RF rendering and enable consistent evaluation at precisely localized RX positions.
\begin{figure}[t!]
    \centering
    \begin{minipage}[t]{0.49\linewidth}   \centering\includegraphics[width=\linewidth]{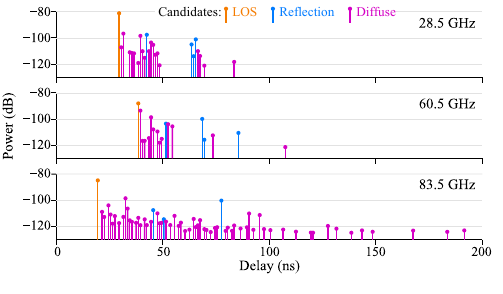}
        \subcaption{{Temporal MPC patterns.}}\label{fig:multiband_delay_profiles}
    \end{minipage}\hfill%
    \begin{minipage}[t]{0.49\linewidth}\centering\includegraphics[width=\linewidth]
        {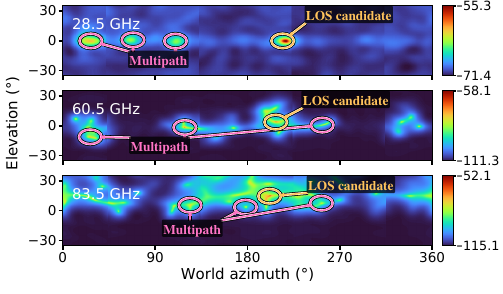}
        \subcaption{{Multi-band angular spectra (dB).}}
        \label{fig:multiband_spectrum_examples}
    \end{minipage}
    
    \caption{\textbf{Multi-band RF propagation characteristics.} LOS: line of sight.}
\label{fig:multiband_examples}
\end{figure}
\subsection{RF Data Processing}
\label{sec:data_processing}
\label{sec:dataset_specs}

For each location, we process the measured RF data to generate spatial-spectrum images and channel-property targets.

\noindent\textbf{Spatial-Spectrum Construction.}
\textit{(1) \textup{28.5\,GHz}.} We construct spatial covariance matrices from the measured complex antenna responses and apply MVDR beamforming~\cite{capon1969spectrum} to estimate received power over different arrival directions, followed by background-noise removal to suppress measurement noise and produce a more consistent RF-image background. \textit{(2) \textup{60.5\,GHz} and \textup{83.5\,GHz}.} Directional horn arrays measure responses from multiple spatial directions; we use the estimated arrival directions and path powers to construct virtual-array covariances and apply beamforming to generate spatial-spectrum images. For all bands, we generate four $800\times800$ spatial-spectrum views and concatenate them into an $800\times3200$ panorama, covering $360^\circ$ in azimuth and approximately $90^\circ$ in elevation, with limited sensitivity to the rare steep ceiling and floor reflections. Additional processing details, including filtering, configuration, loading, and scaling, are provided in the Appendix.

\noindent\textbf{Channel-Property Construction.}
We use MPCs estimated by the space-alternating generalized expectation-maximization (SAGE) algorithm~\cite{fleury1999channel}, which separates propagation paths and estimates their delays, arrival directions, and strengths. These paths provide a common representation of the received channel: each path arrives from a particular direction with a corresponding delay and attenuation. We then compute RSSI by aggregating the received path powers, and derive RMS-DS, AS, and KF from the delay, angular, and power distributions of these paths. Fig.~\ref{fig:multiband_delay_profiles} illustrates their temporal delay-power structure, while Fig.~\ref{fig:multiband_spectrum_examples} shows their spatial distribution over arrival directions. Detailed computation and validity rules are provided in the Appendix.


\subsection{Scene Reconstruction and Visual Priors}
\label{sec:rgb_gaussian_setup}

Accurate scene geometry is required by physics-based ray tracing, while several Gaussian-based RF rendering methods rely on visual priors to initialize their scene representations. We therefore construct aligned 3D scene models and visual priors from the multimodal measurements.

\noindent\textbf{3D Scene Reconstruction.}
We first merge the registered 128-line LiDAR scans to obtain dense scene point clouds and align them with the panoramic RGB observations. Using these measurements as references, we manually reconstruct and refine accurate scene meshes in Blender~\cite{blender} while preserving the RF measurement coordinate system. For ray tracing, mesh surfaces are further assigned material classes, such as glass, metal, and plasterboard, whose electromagnetic properties parameterize RF interactions. Additional scene-model details are provided in the Appendix.

\begin{table*}[!t]
\centering
\caption{\textbf{Six-scene spatial-spectrum prediction at 28.5\,GHz.} PCE is in degrees. MAE and PSNR are in dB. N/A: Sionna RT was not evaluated in Industrial because a refined mesh was unavailable.}
\label{tab:multiscene_density_current}
\scriptsize
\setlength{\tabcolsep}{1pt}
\renewcommand{\arraystretch}{0.99}

\begin{minipage}[t]{0.3\textwidth}
\centering
\begin{tabular*}{\linewidth}{@{\extracolsep{\fill}}lrrr@{}}
\toprule
Method & \textbf{PCE}$\downarrow$ & MAE$\downarrow$ & PSNR$\uparrow$ \\
\midrule
\multicolumn{4}{@{}l}{\textbf{Lobby}} \\
NN & 1.926 & 0.348 & 41.602 \\
RF-3DGS & \textbf{0.399} & 0.414 & 40.578 \\
GSRF & 0.508 & 0.748 & 37.092 \\
WRF-GS & 0.583 & \textbf{0.343} & \textbf{42.241} \\
NeRF$^2$ & 0.447 & 0.414 & 38.994 \\
Sionna RT & 0.681 & 0.563 & 37.429 \\
\midrule
\multicolumn{4}{@{}l}{\textbf{Industrial}} \\
NN & 3.384 & \textbf{0.530} & 37.166 \\
RF-3DGS & \textbf{0.782} & 0.703 & 35.368 \\
GSRF & 2.415 & 6.980 & 19.277 \\
WRF-GS & 2.345 & 0.862 & 34.516 \\
NeRF$^2$ & 1.202 & 0.566 & \textbf{37.289} \\
Sionna RT & N/A & N/A & N/A \\
\bottomrule
\end{tabular*}
\end{minipage}
\hfill
\begin{minipage}[t]{0.3\textwidth}
\centering
\begin{tabular*}{\linewidth}{@{\extracolsep{\fill}}lrrr@{}}
\toprule
Method & \textbf{PCE}$\downarrow$ & MAE$\downarrow$ & PSNR$\uparrow$ \\
\midrule
\multicolumn{4}{@{}l}{\textbf{Hallway}} \\
NN & 3.202 & \textbf{0.608} & \textbf{37.599} \\
RF-3DGS & 1.593 & 1.572 & 28.981 \\
GSRF & 9.079 & 10.454 & 15.030 \\
WRF-GS & 3.998 & 1.933 & 29.487 \\
NeRF$^2$ & 2.029 & 0.862 & 34.606 \\
Sionna RT & \textbf{0.944} & 1.015 & 31.245 \\
\midrule
\multicolumn{4}{@{}l}{\textbf{Courtyard}} \\
NN & 4.460 & 0.377 & 40.298 \\
RF-3DGS & 2.149 & 0.604 & 36.725 \\
GSRF & 1.816 & 2.761 & 27.002 \\
WRF-GS & 1.304 & \textbf{0.375} & \textbf{41.161} \\
NeRF$^2$ & 1.535 & 0.565 & 37.388 \\
Sionna RT & \textbf{0.527} & 0.404 & 39.308 \\
\bottomrule
\end{tabular*}
\end{minipage}
\hfill
\begin{minipage}[t]{0.3\textwidth}
\centering
\begin{tabular*}{\linewidth}{@{\extracolsep{\fill}}lrrr@{}}
\toprule
Method & \textbf{PCE}$\downarrow$ & MAE$\downarrow$ & PSNR$\uparrow$ \\
\midrule
\multicolumn{4}{@{}l}{\textbf{Lecture Room}} \\
NN & 0.828 & 0.313 & 42.254 \\
RF-3DGS & 0.706 & 0.343 & 41.657 \\
GSRF & 0.460 & 1.069 & 34.348 \\
WRF-GS & 0.494 & \textbf{0.304} & \textbf{42.777} \\
NeRF$^2$ & 0.694 & 0.463 & 37.976 \\
Sionna RT & \textbf{0.363} & 0.686 & 34.488 \\
\midrule
\multicolumn{4}{@{}l}{\textbf{Pathway}} \\
NN & 4.161 & 0.297 & 42.924 \\
RF-3DGS & 3.365 & 0.382 & 40.551 \\
GSRF & 5.020 & 1.650 & 34.474 \\
WRF-GS & 1.038 & \textbf{0.260} & \textbf{44.466} \\
NeRF$^2$ & 1.215 & 0.346 & 39.881 \\
Sionna RT & \textbf{0.573} & 0.395 & 39.209 \\
\bottomrule
\end{tabular*}
\end{minipage}
\end{table*}

\noindent\textbf{Visual Priors.}
For Gaussian-based methods that require visual initialization, we use the reconstructed visual scene to initialize Gaussian primitives before RF training. Specifically, we render posed RGB views from the refined scene models and use them to construct the visual Gaussian representation; for the Industrial scene, we instead use the measured RGB images with COLMAP, a structure-from-motion software package~\cite{schoenberger2016sfm}. The resulting Gaussian geometry provides a structured spatial prior for learning direction-dependent RF
attributes, facilitating their association with physical surfaces and potentially supporting downstream analysis of material-dependent RF propagation properties. Additional visual reconstruction details are provided in the Appendix.

\section{Benchmark Design}
\label{sec:benchmark_design}
\subsection{Tasks}
We evaluate RF prediction from two complementary perspectives: \textbf{RF spatial-spectrum prediction}, which evaluates the directional structure of radio propagation, and \textbf{channel-property prediction}, which evaluates statistical characteristics of the wireless channel. 

\phantomsection
\noindent$\bullet$ \textbf{Task 1: Spatial-Spectrum Prediction.}
\label{sec:benchmark_metrics}
A spatial spectrum is an RF image in which each pixel represents the received signal strength from a particular arrival direction defined by azimuth and elevation. It characterizes how RF energy propagates through the environment and arrives at the receiver after interactions such as reflection, scattering, and blockage. Accurately predicting this directional structure is important for understanding RF propagation and supporting applications such as beam selection and localization.

\noindent\textbf{Metrics.} We report \textit{(1) peak signal-to-noise ratio (PSNR)} and \textit{(2) mean absolute error (MAE)} for full-spectrum fidelity. Strong directional arrivals can dominate channel behavior while occupying few pixels. Replacing strong-peak pixels in measured spectra still yields PSNR values of at least 29.76\,dB (Table~\ref{tab:psnr_peak_ablation}). To evaluate dominant-arrival accuracy, we define \textit{(3) peak correspondence error (PCE)} as the minimum 3D angular distance~\cite{hannan2025doaerrors} from the strongest reference peak to any predicted local peak that meets a predefined strength threshold, averaged across RX locations. If no predicted peak meets the threshold, that RX is assigned $180^\circ$. PCE measures whether the dominant reference arrival is represented, regardless of the rank of its matched predicted peak.
Lower MAE and PCE and higher PSNR indicate better performance. MAE and PSNR are reported in dB and PCE in degrees.

\phantomsection
\noindent$\bullet$ \textbf{Task 2: Channel-Property Prediction.}
Beyond directional spectra, we evaluate statistical properties that summarize complementary characteristics of the wireless channel. These properties are important for characterizing received signal quality and multipath propagation in wireless communication and sensing.

\noindent\textbf{Metrics.} We consider four representative channel properties: \textit{(1) RSSI} measures the aggregate received signal power; \textit{(2) RMS-DS} characterizes the temporal dispersion of multipath arrivals and thus the extent to which signals arrive at different delays; \textit{(3) AS} measures the angular dispersion of received energy across different arrival directions; and \textit{(4) KF} characterizes the relative strength of a dominant propagation component compared with the remaining multipath components. Together, they capture channel strength, temporal dispersion, angular dispersion, and dominant-path structure. Prediction accuracy is evaluated using MAE and root-mean-square error (RMSE), reported in dB for RSSI and KF, ns for RMS-DS, and degrees for AS; lower values indicate better performance.


\subsection{Experimental Setup}
\label{sec:experimental_setup}
RF rendering methods differ in their scene representations and required priors. We preserve these method-specific inputs while evaluating all methods under a common prediction protocol. 
We select five representative methods spanning the three major RF rendering families: (1) NeRF$^2$ for implicit neural fields; (2) RF-3DGS, GSRF, and wireless radiation field reconstruction with 3DGS (WRF-GS) for explicit Gaussian representations; and (3) Sionna RT for differentiable ray tracing.\footnote{RF-3DGS additionally uses a visual prior. We compare RF-3DGS, GSRF, and WRF-GS with and without RGB initialization in the Appendix.} We additionally include nearest-neighbor (NN) interpolation as a simple classical baseline that has been largely overlooked in prior RF rendering evaluations. Methods not included either lack complete public implementations~\cite{chen2025rfscape,chen2024rfcanvas,bu2026snrft}, require incompatible measurement inputs~\cite{yang2026graf,lu2024newrf_icml}, do not directly support our prediction targets~\cite{levie2021radiounet,lee2023pmnet,huang2026map2aps}, or follow representation designs already covered by the selected methods~\cite{shen2026gaigs}.

NeRF$^2$ and WRF-GS explicitly use TX coordinates, RF-3DGS uses registered RGB Gaussian priors, and Sionna RT requires refined scene geometry, materials, and antenna configurations. 
WRF-GS uses the adapted pruning configuration described in Appendix~\ref{app:wrfgs_adaptation}, which explains the original pruning failure and the modification.
Per-method RF inputs, training and prediction requirements, and benchmark adaptations are detailed in the Appendix.


\section{Results and Analysis}
\label{sec:results}

\subsection{RF Spatial-Spectrum Prediction}
\label{sec:results_scene}
We compare spatial-spectrum prediction across six measured 28.5\,GHz scenes under the same evaluation protocol (Table~\ref{tab:multiscene_density_current}). All methods use common test RX locations within each scene, allowing us to compare both full-spectrum reconstruction and directional correspondence to the dominant measured arrival. We have the following observations:
\textit{(1) Local measurements provide strong full-spectrum reconstruction.}
NN achieves the lowest MAE in Industrial and Hallway, while WRF-GS leads MAE and PSNR in Lobby, Courtyard, Lecture Room, and Pathway. Despite being a simple and classical method that has been largely overlooked in prior RF rendering evaluations, NN shows that nearby measurements can already provide a strong estimate of the overall spatial spectrum.
\textit{(2) Full-spectrum fidelity does not imply accurate dominant-arrival correspondence.}
Among the five scenes supported by Sionna RT, it has the lowest PCE in four, while RF-3DGS leads in Lobby. For example, in Lobby, RF-3DGS reduces PCE from NN's $1.926^\circ$ to $0.399^\circ$. \textit{This suggests that geometric structure helps predict peaks near the dominant measured arrival direction}: Sionna RT constrains predictions through explicit propagation paths, while RF-3DGS anchors RF responses to a geometry-aware Gaussian representation.
\textit{(3) Learned representations are sensitive to both scene structure and  supervision density.}
Performance differences across scenes cannot be attributed to multipath complexity alone. Hallway and Industrial contain only 3 and 4 training RXs, respectively, compared with 32 in Lecture Room, providing substantially weaker spatial supervision for learned fields. Also, GSRF's PCE increases from $0.460^\circ$ in Lecture Room to $9.079^\circ$ in Hallway, while RF-3DGS changes from $0.706^\circ$ to $1.593^\circ$. 
\textit{These results indicate that representation choice and measurement coverage jointly determine spatial generalization}, with RF-3DGS showing comparatively stable directional prediction while several other learned representations exhibit larger errors under limited supervision.

\begin{table}[!t]
\centering
\caption{\textbf{PSNR after strong-peak replacement.}
Strong-peak pixels are replaced by median values. PSNR is evaluated over all pixels.}
\label{tab:psnr_peak_ablation}
\scriptsize\setlength{\tabcolsep}{1pt}\renewcommand{\arraystretch}{1.0}
\begin{tabular*}{\linewidth}{@{\extracolsep{\fill}}lrrrrrr@{}}\toprule
 & Lobby & Industrial & Hallway & Courtyard & Lecture & Pathway \\\midrule
PSNR (dB) & 37.37 & 31.38 & 29.76 & 36.68 & 32.28 & 37.62 \\
\bottomrule\end{tabular*}
\end{table}

\subsection{Impact of Frequency Band}
\label{sec:matched_lobby_frequency}

The 60.5\,GHz and 83.5\,GHz spectra show more fragmented clusters of RF energy than the 28.5\,GHz spectra (Fig.~\ref{fig:multiband_spectrum_examples}). At shorter wavelengths, surfaces are rougher relative to the wavelength, which can weaken specular reflections and strengthen diffuse scattering. The 28.5\,GHz spectra come from measured array responses, whereas the higher-band spectra are synthesized from horn-array MPCs. Both propagation and the measurement and processing differences can contribute to the observed patterns.

Spatial-spectrum prediction errors vary across these frequency bands (Table~\ref{tab:matched_lobby_frequency}). Specifically, RF-3DGS shows substantially worse PCE at 60.5\,GHz and 83.5\,GHz, suggesting that its geometry-constrained Gaussian representation may struggle to capture more complex and fragmented propagation components. In contrast, the more flexible implicit representation of NeRF$^2$ achieves the lowest PCE at both higher bands. Sionna RT and NN also show increased PCE. Method rankings therefore depend on the band and evaluation metric.

\begin{table}[!t]
\centering
\caption{\textbf{Lobby spatial holdouts.} PCE is in degrees. MAE and PSNR are in dB.}
\label{tab:lobby_area_rotation_macro}
\begin{minipage}[c]{0.65\linewidth}
\scriptsize
\setlength{\tabcolsep}{1.1pt}
\renewcommand{\arraystretch}{1.02}
\begin{tabular*}{\linewidth}{@{\extracolsep{\fill}}lrrr@{}}
\toprule
Method & \textbf{PCE}$\downarrow$ & MAE$\downarrow$ & PSNR$\uparrow$ \\
\midrule
NN & 12.923 & 0.716 & 34.676 \\
RF-3DGS & 3.565 & 0.935 & 34.221 \\
GSRF & 10.959 & 7.531 & 19.961 \\
WRF-GS & 1.325 & 0.596 & \textbf{38.159} \\
NeRF$^2$ & \textbf{0.439} & \textbf{0.513} & 37.830 \\
Sionna RT & 0.516 & 0.585 & 37.402 \\
\bottomrule
\end{tabular*}
\end{minipage}
\hfill
\begin{minipage}[c]{0.33\linewidth}
\centering
\includegraphics[width=\linewidth]{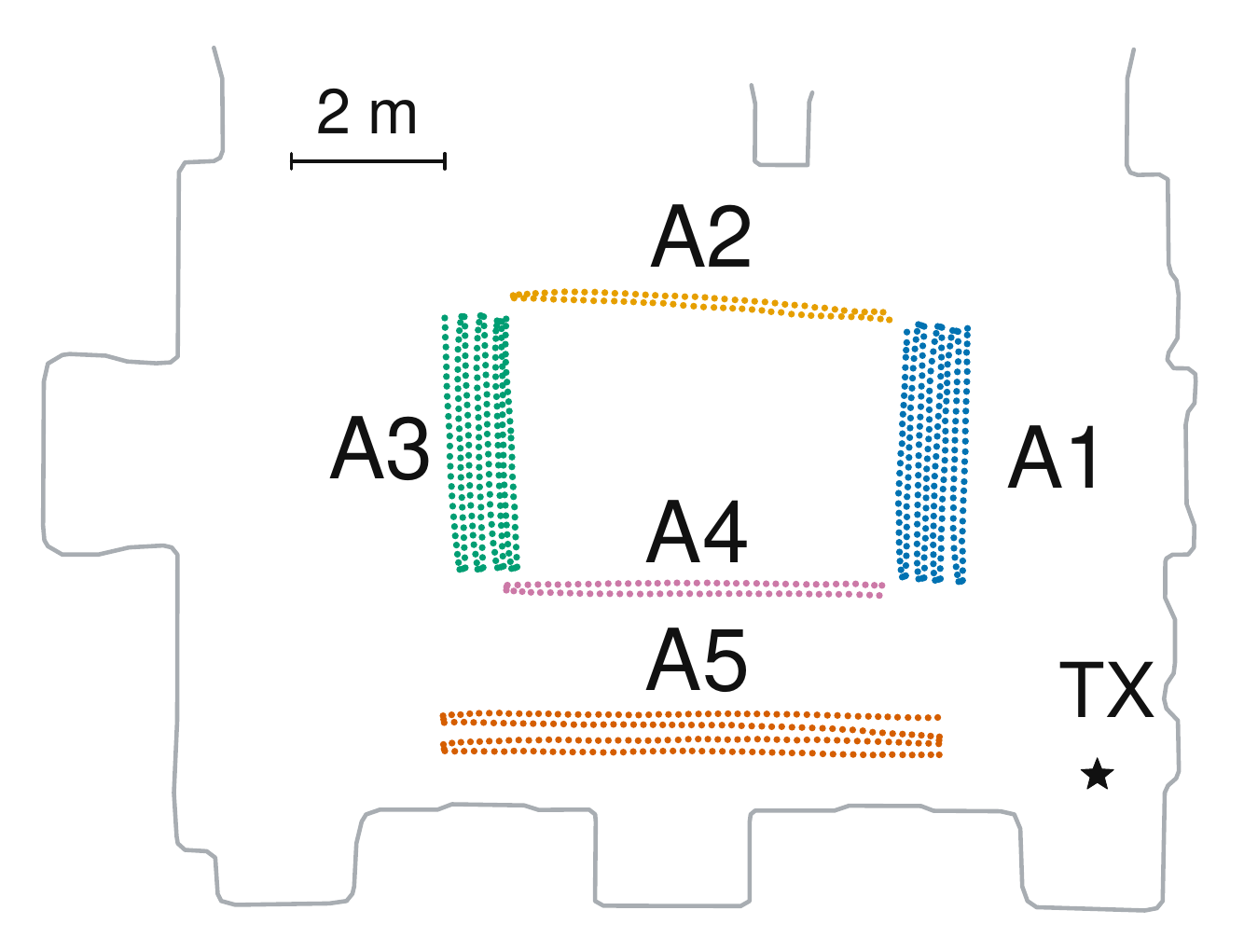}
\end{minipage}
\end{table}

\begin{table}[!t]
\centering
\caption{\textbf{Lobby spatial-spectrum PCE across bands ($^\circ$, $\downarrow$).}}
\label{tab:matched_lobby_frequency}
\scriptsize
\setlength{\tabcolsep}{1pt}
\renewcommand{\arraystretch}{1.02}
\begin{tabular*}{\linewidth}{@{\extracolsep{\fill}}lrrrrrr@{}}
\toprule
Band (GHz) & NN & RF-3DGS & GSRF &
\shortstack{WRF-GS} & NeRF$^2$ & Sionna RT \\
\midrule
28.5 & 0.382 & 0.470 & 0.383 & 0.492 & 0.480 & \textbf{0.317} \\
60.5 & 2.725 & 3.186 & 1.893 & 1.800 & \textbf{1.283} & 4.991 \\
83.5 & 3.861 & 2.332 & 2.292 & 1.567 & \textbf{0.918} & 6.965 \\
\bottomrule
\end{tabular*}
\end{table}
\subsection{Spatial Generalization}
\label{sec:results_spatial_generalization}

\noindent\textbf{Experiment.} We test cross-area generalization in the 28.5\,GHz Lobby with TX1 fixed. Each fold holds out one of five areas in full and selects training RXs from the other four at a nominal density of 0.538\,m$^{-2}$. \ifdefined\ArxivCombined Figure~\ref{fig:app_sampling_design}(c) in the Appendix\else Panel (c) of the supplementary train/test sampling figure\fi\ shows the training and test locations in each fold. Table~\ref{tab:lobby_area_rotation_macro} reports the unweighted mean across the five folds.

\noindent\textbf{Observations.}
NeRF$^2$ has the lowest MAE and PCE across the held-out areas (Table~\ref{tab:lobby_area_rotation_macro}). RF-3DGS and GSRF yield worse MAE and PSNR than NN, while both improve PCE. The RGB-prior ablation in \ifdefined\ArxivCombined Appendix~\ref{app:rgb_prior_ablation}\else the Appendix\fi\ shows that visual initialization reduces RF-3DGS's MAE from 0.699\,dB to 0.414\,dB in local reconstruction, supporting a benefit from geometric priors. \textit{However, this also suggests a trade-off: visually anchored Gaussians associate RF responses with physical surfaces, facilitating interpretable representations and potential downstream material analysis, but fixed Gaussian geometry may limit modeling flexibility when generalizing to unseen regions.}
For a specular reflection, the received rays can be interpreted as originating from a virtual image source behind the reflecting surface. NeRF$^2$ may represent such effective sources more flexibly in its implicit field, helping preserve sharp reflected arrivals across different RX locations. In contrast, RF-3DGS anchors its Gaussian representation to visual geometry, which may spread the reflected response over physical surfaces and make sharp, view-dependent propagation harder to extrapolate to unseen areas. Sionna RT remains competitive because its explicit geometry directly constrains propagation paths, while NN must reuse measurements from outside the held-out area, where propagation conditions may differ.

\subsection{Impact of Sampling Density}
\label{sec:density_study}
\noindent\textbf{Experiment.}
We vary the RF sampling density in the Lobby scene to study how different representations learn from different amounts of RF supervision. We use nested training sets from sparse to dense sampling while keeping the test RXs and scene priors fixed. Table~\ref{tab:lobby_density_v1} reports spatial-spectrum scores across densities. Additional results are provided in the Appendix.

\noindent\textbf{Observations.}
\textit{(1) Strong physical priors help recover dominant-arrival directions under sparse supervision.} At the lowest density, Sionna RT achieves the lowest PCE, while NN achieves the lowest MAE. Sionna RT benefits from scene geometry that constrains propagation paths, leaving only a small number of material-related parameters to calibrate from RF measurements.
\textit{(2) More expressive learned representations benefit from additional RF supervision.} As sampling density increases, RF-3DGS's MAE decreases substantially, suggesting that its richer Gaussian representation requires more measurements to learn spatially varying RF responses but becomes more effective once sufficient supervision is available.
\textit{(3) Dense measurements eventually favor direct interpolation.} At the highest density, NN achieves the lowest MAE because a training RX is likely to be very close to each test location, allowing the measured spectrum to be directly reused. However, this performance comes at the cost of much denser RF data collection. Together, these results suggest a trade-off between representation complexity and data efficiency.

\begin{table}[!t]
\centering
\caption{\textbf{Spatial-spectrum prediction versus RX density (m$^{-2}$).} PCE is in degrees. MAE is in dB.}
\label{tab:lobby_density_v1}
\scriptsize
\setlength{\tabcolsep}{1pt}
\renewcommand{\arraystretch}{1.02}
\begin{tabular*}{\linewidth}{@{\extracolsep{\fill}}lrrrrrr@{}}
\toprule
& \multicolumn{2}{c}{0.108}
& \multicolumn{2}{c}{0.538}
& \multicolumn{2}{c}{16.450} \\
\cmidrule(lr){2-3}
\cmidrule(lr){4-5}
\cmidrule(lr){6-7}
Method
& \textbf{PCE}$\downarrow$ & MAE$\downarrow$
& \textbf{PCE}$\downarrow$ & MAE$\downarrow$
& \textbf{PCE}$\downarrow$ & MAE$\downarrow$ \\
\midrule
NN & 4.652 & \textbf{0.551} & 1.926 & 0.348 & \textbf{0.243} & \textbf{0.234} \\
RF-3DGS & 6.938 & 0.716 & \textbf{0.399} & 0.414 & 0.409 & 0.264 \\
GSRF & 16.555 & 14.783 & 0.508 & 0.748 & 0.321 & 0.735 \\
WRF-GS & 1.693 & 0.791 & 0.583 & \textbf{0.343} & 1.424 & 0.315 \\
NeRF$^2$ & 0.894 & 0.593 & 0.447 & 0.414 & 0.855 & 0.392 \\
Sionna RT & \textbf{0.539} & 0.561 & 0.681 & 0.563 & 0.676 & 0.558 \\
\bottomrule
\end{tabular*}
\end{table}

\begin{table}[!t]
\centering
\caption{\textbf{RSSI and angular-spread prediction RMSE.}}
\label{tab:rssi_methods}
\scriptsize
\setlength{\tabcolsep}{1pt}
\renewcommand{\arraystretch}{1.02}
\begin{tabular*}{\linewidth}{@{\extracolsep{\fill}}lrrrrrr@{}}
\toprule
Property & NN & RF-3DGS & GSRF & \shortstack{WRF-GS} & NeRF$^2$ & Sionna RT \\
\midrule
RSSI (dB) & 2.835 & \textbf{2.018} & 2.593 & 2.348 & 2.133 & 3.180 \\
AS ($^\circ$) & 34.835 & 44.304 & 40.396 & 49.389 & 87.909 & \textbf{25.791} \\
\bottomrule
\end{tabular*}
\end{table}

\begin{table}[!t]
\centering
\caption{\textbf{RMS-DS and KF prediction RMSE.} The two targets have 162 and 161 test RXs, respectively.}
\label{tab:delay_kf_methods}
\scriptsize
\setlength{\tabcolsep}{2pt}
\renewcommand{\arraystretch}{1.02}
\begin{tabular*}{\linewidth}{@{\extracolsep{\fill}}lrr@{}}
\toprule
Method & RMS-DS (ns) & KF (dB) \\
\midrule
NN & \textbf{2.504} & \textbf{2.625} \\
Sionna RT & 2.709 & 6.729 \\
\bottomrule
\end{tabular*}
\end{table}

\subsection{Channel Property Prediction}
\label{sec:additional_rf_indices}

\noindent\textbf{Experiment.}
Beyond spatial-spectrum prediction, we evaluate four channel properties important to wireless communication: RSSI, RMS-DS, AS, and KF, using the same split in the 28.5\,GHz Lobby scene (Tables~\ref{tab:rssi_methods} and~\ref{tab:delay_kf_methods}). RSSI measures aggregate received power, while AS is computed from the predicted spatial spectrum. For RMS-DS and KF, we compare NN and Sionna RT. The evaluated learned RF renderers predict delay-integrated spectra and do not provide these two channel properties.

\noindent\textbf{Observations.}
\textit{(1) Aggregate received power is relatively easy to learn.}
RSSI RMSE ranges from 2.018\,dB for RF-3DGS to 3.180\,dB for Sionna RT.
\textit{(2) Delay-resolved modeling remains limited in learned RF fields.}
The evaluated learned RF-field methods model delay-aggregated spatial responses, limiting their ability to resolve temporal multipath structure. In contrast, Sionna RT explicitly models path delays and powers, achieving RMS-DS accuracy close to NN.
\textit{(3) Angular-spread accuracy varies across methods.}
Sionna RT has the lowest AS RMSE, followed by NN. Learned renderers have higher AS errors but lower RSSI errors than Sionna RT.
\textit{(4) Sionna RT estimates KF less accurately than NN.}
The KF RMSE is 6.729\,dB for Sionna RT and 2.625\,dB for NN, reflecting errors in the direct-to-multipath power ratio.

\subsection{Sampling Density with RSSI Prediction}
\label{sec:results_rssi_density}
To examine the trade-off between measurement cost and RSSI accuracy, we evaluate eight nested training sets with different sampling densities (Table~\ref{tab:rssi_density}). Geometry-aware RF-3DGS is competitive under sparse measurements, where its geometric prior can help compensate for limited RF supervision. As sampling density increases, however, NeRF$^2$ improves overall and eventually outperforms the other methods, suggesting that its flexible implicit representation better fits the complex mapping from spatial RF responses to aggregate received power, while the geometry-constrained representation of RF-3DGS retains residual modeling errors.

\subsection{Inference Speed}
Inference efficiency varies substantially across RF representations. Among the learned renderers, RF-3DGS and WRF-GS achieve the lowest latency because their explicit primitives support efficient parallel rasterization, whereas NeRF$^2$ is substantially slower due to dense neural-field sampling and network evaluation along rays. Sionna lies between these learned representations. For these two splatting methods, latency also increases with output angular resolution because more pixels must be rasterized despite graphics processing unit (GPU) parallelism. \ifdefined\ArxivCombined Appendix~\ref{app:training_inference} reports Lobby TX1 update and inference times. GPU runs use one RTX A6000, with native training batches and resolutions and four inference views per RX.\else The supplementary material reports Lobby TX1 update and inference times. GPU runs use one RTX A6000, with native training batches and resolutions and four inference views per RX.\fi

\begin{table}[!t]
\centering
\caption{\textbf{RSSI prediction RMSE (dB) versus RX density (m$^{-2}$).}}
\label{tab:rssi_density}
\scriptsize\setlength{\tabcolsep}{1pt}\renewcommand{\arraystretch}{1.02}
\begin{tabular*}{\linewidth}{@{\extracolsep{\fill}}lrrrrrrrr@{}}
\toprule
Method & 0.108 & 0.215 & 0.538 & 1.610 & 3.550 & 5.380 & 10.760 & 16.450 \\
\midrule
NN & 3.032 & 2.883 & 2.835 & 1.950 & 1.648 & 1.251 & 1.208 & 1.213 \\
RF-3DGS & 3.569 & 2.875 & \textbf{2.018} & \textbf{1.807} & 1.367 & 1.456 & 1.173 & 1.260 \\
NeRF$^2$ & \textbf{2.864} & 2.984 & 2.133 & 1.915 & \textbf{1.356} & \textbf{1.082} & \textbf{1.034} & \textbf{1.033} \\
Sionna RT & 3.627 & 3.136 & 3.180 & 3.355 & 3.367 & 3.388 & 3.381 & 3.440 \\
\bottomrule
\end{tabular*}
\end{table}

\section{Conclusion and Discussion}
We establish a first large-scale, multi-band, multimodal real-world RF benchmark and systematically evaluate representative RF rendering methods. Our results reveal complementary strengths and limitations across scenes, frequencies, spaces, and sampling densities, showing that no single representation consistently performs best across all settings.
Beyond RF rendering, this benchmark can support a broad range of applications, including wireless networking, RF imaging, SLAM, and RF digital twins.

\section*{Large Language Model (LLM) Usage Statement}
OpenAI Codex (GPT-6.1-sol) was used to configure software environments for the evaluated methods, implement train/test sampling, modify experimental scripts, and orchestrate all benchmark runs. It also assisted in diagnosing the initial failure of WRF-GS, which was caused by Gaussian pruning. OpenAI ChatGPT was used to check manuscript grammar and improve formatting and terminology consistency. All artificial intelligence (AI)-assisted configurations, experimental results, and manuscript revisions were reviewed and verified by the authors, who take full responsibility for the final paper.


\par\addvspace{14pt}
\Needspace{10\baselineskip}
\pdfbookmark[0]{Appendix}{appendix-start}
{\noindent\LARGE\bfseries Appendix\par}
\addvspace{5pt}
\appendix
\setcounter{footnote}{0}
\renewcommand{\theHfigure}{supp.\arabic{figure}}
\renewcommand{\theHtable}{supp.\arabic{table}}
\renewcommand{\theHequation}{supp.\arabic{equation}}

\noindent\textbf{Overview.} Section A describes RF image construction and background processing. Section B presents the datasets, scene representations, sampling strategies, and measured channel properties. Section C explains method implementations and adaptations. Section D defines the evaluation metrics. Section E reports additional experiments and analyses. Section F discusses future research directions.

\section{RF Image Processing}
\label{app:contents_rf_image_construction_beamforming}
\subsection{RF Image for \texorpdfstring{28.5\,GHz}{28.5 GHz} Measurement}
\label{app:measured_array_mvdr}
At 28.5\,GHz, each antenna acquisition contains complex channel responses from four $8\times8$ antenna arrays~\cite{caudill2021sounder,gentile2024contextaware}, with each array covering approximately a $90^\circ$ azimuthal field of view, as shown in Fig.~\ref{fig:receiver_hardware_comparison}. For each delay bin, the sounder records a complex response at every antenna element, whose magnitude and phase characterize the received signal at that delay. We use these element-wise responses to estimate the signal power arriving from different azimuth and elevation directions.

\par\addvspace{\intextsep}
\noindent\begin{minipage}{\linewidth}
  \centering
  \includegraphics[width=\linewidth]{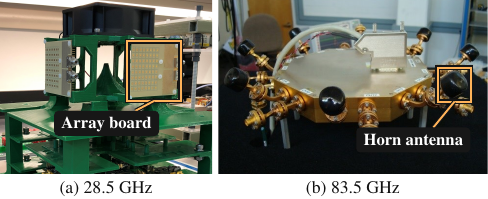}
  \captionof{figure}{\textbf{28.5\,GHz planar-array receiver and 83.5\,GHz switched-horn receiver.} The 60.5\,GHz system also uses a switched horn array.}
\label{fig:receiver_hardware_comparison}
\end{minipage}\par\addvspace{\intextsep}

\begin{figure*}[!t]
\centering
\includegraphics[width=\textwidth]{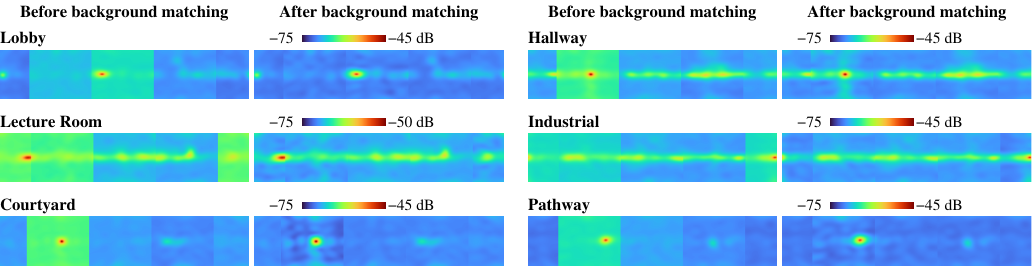}
\caption{\textbf{Background matching of $8\times8$ measured-array spectra at 28.5\,GHz.} Before correction, the four array views can exhibit different background levels, producing visible discontinuities across view boundaries. After background matching, the background levels are substantially more consistent across the four views while the dominant directional arrivals are preserved.}
\label{fig:app_background_matching_28}
\label{fig:app_background_matching_1}
\label{fig:app_aperture_median_all}
\label{fig:app_background_matching_2}
\label{fig:app_aperture_p90_all}
\end{figure*}

For each array, let $A\in\mathbb{C}^{N_d\times M}$ contain the measured complex responses, where $N_d$ is the number of delay bins and $M$ is the number of antenna elements ($M=64$ for the full $8\times8$ array). Each row of $A$ contains the array response at one delay bin. We first compute the spatial covariance matrix
\[
R_{\rm raw}
=
A^{\mathsf T}\overline{A}/N_d.
\]
To improve numerical stability and robustness to measurement noise and array/model mismatch, we apply diagonal loading,
\[
R=R_{\rm raw}+\delta I,
\]
where $I$ is the $M\times M$ identity matrix and $\delta$ is set to $1\,\%$ of the mean diagonal power of $R_{\rm raw}$. This regularization improves the conditioning of $R$ for inversion while keeping the loading proportional to the measured signal power.

For a queried direction $\Omega=(\phi,\theta)$, where $\phi$ and $\theta$ denote azimuth and elevation, $\boldsymbol{a}(\Omega)\in\mathbb{C}^{M}$ is the steering vector describing the expected phase pattern across the antenna elements for a signal arriving from that direction. MVDR~\cite{capon1969spectrum} estimates the received power from $\Omega$ as
\begin{equation}
P_{\mathrm{MVDR}}(\Omega)
=
\left[
\boldsymbol{a}^{H}(\Omega)
R^{-1}
\boldsymbol{a}(\Omega)
\right]^{-1},
\end{equation}
where $(\cdot)^H$ denotes the conjugate transpose. We evaluate this response over the azimuth--elevation grid of each array to obtain one directional RF view. Finally, the four approximately $90^\circ$ views are concatenated according to their physical orientations to form a $360^\circ$ azimuthal RF panorama.

\begin{figure*}[t!]
\centering
\includegraphics[width=\textwidth]{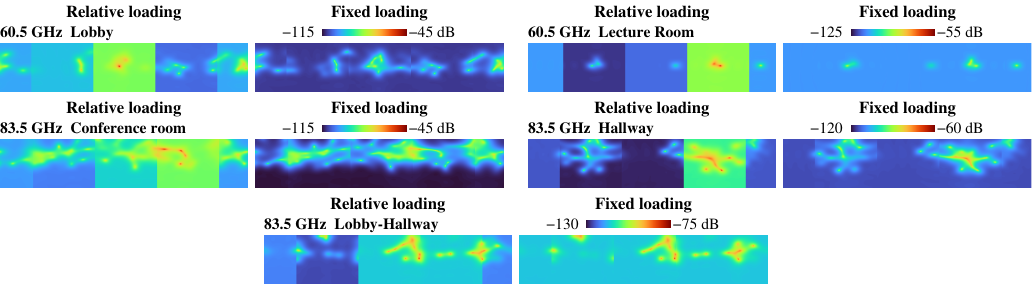}
\caption{\textbf{MPC-derived $8\times8$ spectra under relative and fixed loading.}}
\label{fig:app_background_matching_highband}
\end{figure*}

\noindent\textbf{Background Postprocessing.}
\label{app:board_background}
Even in directions without a strong RF arrival, the measured spectra contain nonzero background energy due to receiver noise and the beamforming processing as shown in Fig.~\ref{fig:app_background_matching_28}. Moreover, this background is not consistent across the four arrays: receiver-noise levels differ between boards, and the relative diagonal loading can further raise the background when a board receives a strong signal. These board-dependent differences do not represent meaningful directional propagation, but a learned model may nevertheless attempt to fit them. We therefore align the four views of each acquisition to a common background level.
\begin{equation}
\widetilde P_b(\Omega)=\max\{P_b(\Omega)-(c_b-c_\star),0\}.
\label{eq:board_background_correction}
\end{equation}
Here, $\widetilde P_b(\Omega)$ is the corrected power and $P_b(\Omega)$ is the original MVDR power. For board $b$, we rank delay bins by power averaged across all 64 elements and estimate noise power $n_b$ by averaging over the lowest-power half of the bins and the selected elements. The background is $c_b=n_b+\delta_b$, where $\delta_b$ is the diagonal load of board $b$ and $c_\star=\min_b c_b$. We subtract the excess background in linear power before conversion to dB, clipping negative values to zero.


\subsection{RF Image for \texorpdfstring{60.5\,GHz and 83.5\,GHz}{60.5 GHz and 83.5 GHz} Measurements}
\label{app:mpc_spectrum_synthesis}
The 60.5\,GHz and 83.5\,GHz measurements~\cite{papazian2015sounders} use highly directional horn antennas rather than dense antenna arrays. At these higher frequencies, the received signal is weaker, so directional antennas provide the gain needed to reliably measure propagation paths. However, the horns observe only a discrete set of directions and therefore do not directly provide the dense element-wise complex responses available from the $8\times8$ arrays at 28.5\,GHz. Instead, the released measurements provide detected MPCs, including their arrival directions and received powers.

To match the four-view representation at 28.5\,GHz, we synthesize the covariance of each virtual $8\times8$ board from the measured MPCs. For each RX, all four virtual boards use the same measured MPC list, retaining valid paths within 40\,dB of the strongest path. Each path contributes the outer product of its steering vector, weighted by its linear power and the board's directional element-power gain (3GPP TR~38.901~\cite{3gpp2024channel}). We sum these contributions incoherently because the MPC catalog has no complex path phases.
For the fixed-load spectra, we query MVDR directly along each pixel-center ray, convert the power to dB, and apply the same fixed $+35.4$\,dB offset across RXs and views in both bands. This common preprocessing offset comes from a historical comparison of 28.5\,GHz Lobby MPC and measured-array spectra. We concatenate the four approximately $90^\circ$ views to form a $360^\circ$ RF panorama.

\noindent\textbf{Background Processing.}
Relative diagonal loading raises the spectral background at RXs with stronger MPCs. We therefore use a fixed diagonal load across RXs, virtual boards, and apertures within each band.
We set $\delta_{60.5}\approx2.12\times10^{-15}$ and $\delta_{83.5}\approx8.73\times10^{-16}$ on the linear-power scale of the synthesized covariance. We evaluated nine loads on 86 training RXs per band, in 5\,dB steps from $-20$\,dB to $+20$\,dB around pilot loads of $6.72\times10^{-15}$ and $8.73\times10^{-15}$, respectively. We selected the loads to balance background consistency and preservation of weak MPC peaks.
Figure~\ref{fig:app_background_matching_highband} compares the spectra produced with relative and fixed diagonal loading.

\section{Dataset}\label{app:contents_dataset_and_rf_processing}
This section describes the measured scenes, available visual and geometric assets, and selection of RX locations for training and testing. We also summarize the measured channel properties and their spatial variation.

\begin{figure*}[!tp]
  \centering
  \includegraphics[width=\textwidth]{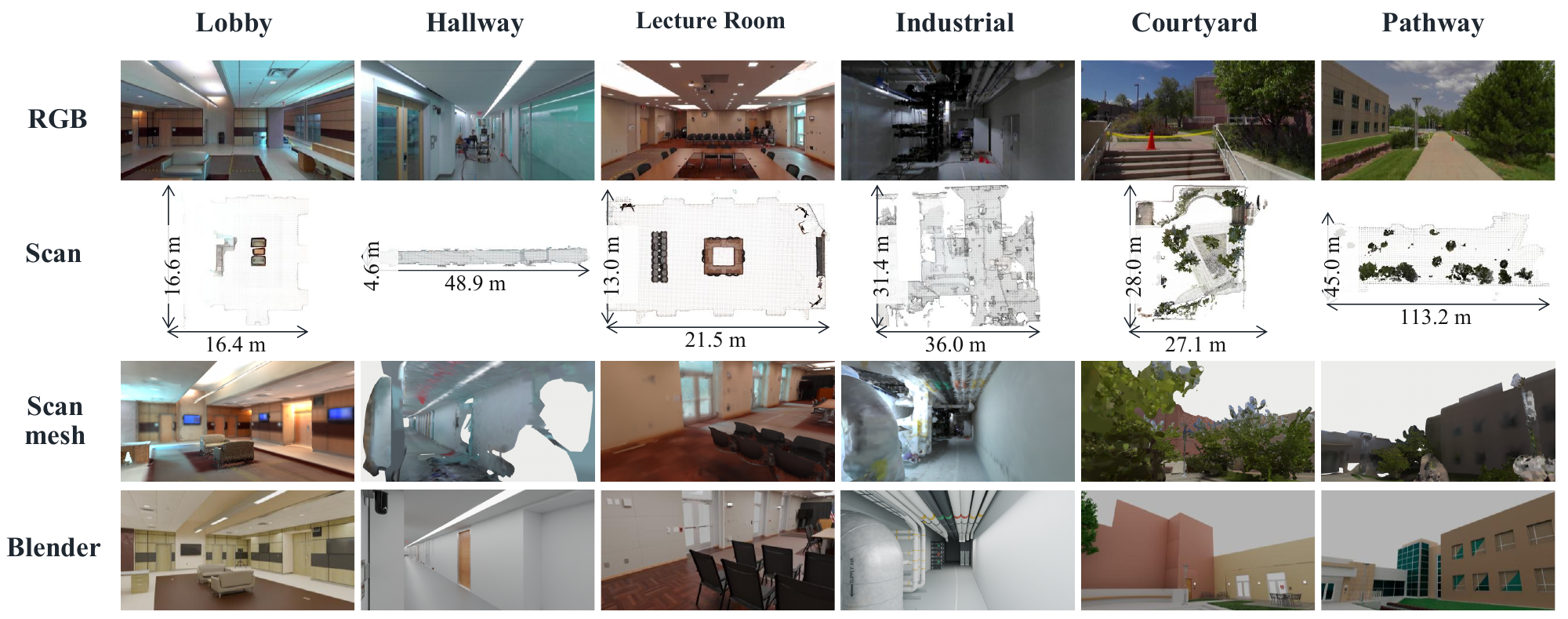}
  \caption{\textbf{Multimodal scene assets.} The scan meshes retain their original vertex colors and are rendered from the corresponding Blender viewpoints. The Industrial Blender panel shows the Area~1 service corridor reconstructed for visual comparison. Measured RGB views are not pose-matched to the renders.}
  \label{fig:app_scene_assets_all}
\end{figure*}

\begin{table*}[t]
\centering
\scriptsize
\setlength{\tabcolsep}{3.5pt}
\caption{\textbf{Per-scene measurement and sampling details.} Each eligible RX acquisition has a nonempty MPC record and contributes four RF views.}
\label{tab:app_band_inventory}
\begin{tabular*}{\textwidth}{@{\extracolsep{\fill}}llrrrrrr@{}}
\toprule
Frequency (GHz) & Scene & Area (m$^2$) & Density (m$^{-2}$) & RX areas & \# of TX & Eligible RX & RF views \\
\midrule
28.5 & Lobby         & 272.9    & 19.6 to 20.6   & 5 & 4 & 3231 & 12\,924 \\
28.5 & Lecture Room  & 279.0    & 25.3 to 29.2   & 4 & 4 & 6491 & 25\,964 \\
28.5 & Hallway       & 226.6    & 169.5 to 182.7 & 2 & 2 & 2184 & 8736 \\
28.5 & Industrial    & 1128.9 & 43.4 to 156.3  & 4 & 4 & 3105 & 12\,420 \\
28.5 & Courtyard     & 1552.1 & 43.2 to 118.3  & 2 & 4 & 2905 & 11\,620 \\
28.5 & Pathway       & 5098.3 & 32.5 to 115.2  & 3 & 3 & 2071 & 8284 \\
\midrule
60.5 & Lobby         & 111.8 & 20.6 to 30.1 & 2 & 2 & 4956 & 19\,824 \\
60.5 & Lecture Room  & 98.5  & 46.7       & 3 & 1 & 4261 & 17\,044 \\
\midrule
83.5 & Conference room & 96.3  & 3.0 to 3.2 & 1 & 2 & 472    & 1888 \\
83.5 & Hallway         & 72.8  & 16.0     & 1 & 1 & 1032 & 4128 \\
83.5 & Lobby--Hallway  & 282.8 & 1.1 to 1.6 & 1 & 5 & 1198 & 4792 \\
\bottomrule
\end{tabular*}
\end{table*}

\begin{figure*}[!tp]
  \centering
  \includegraphics[width=\textwidth]{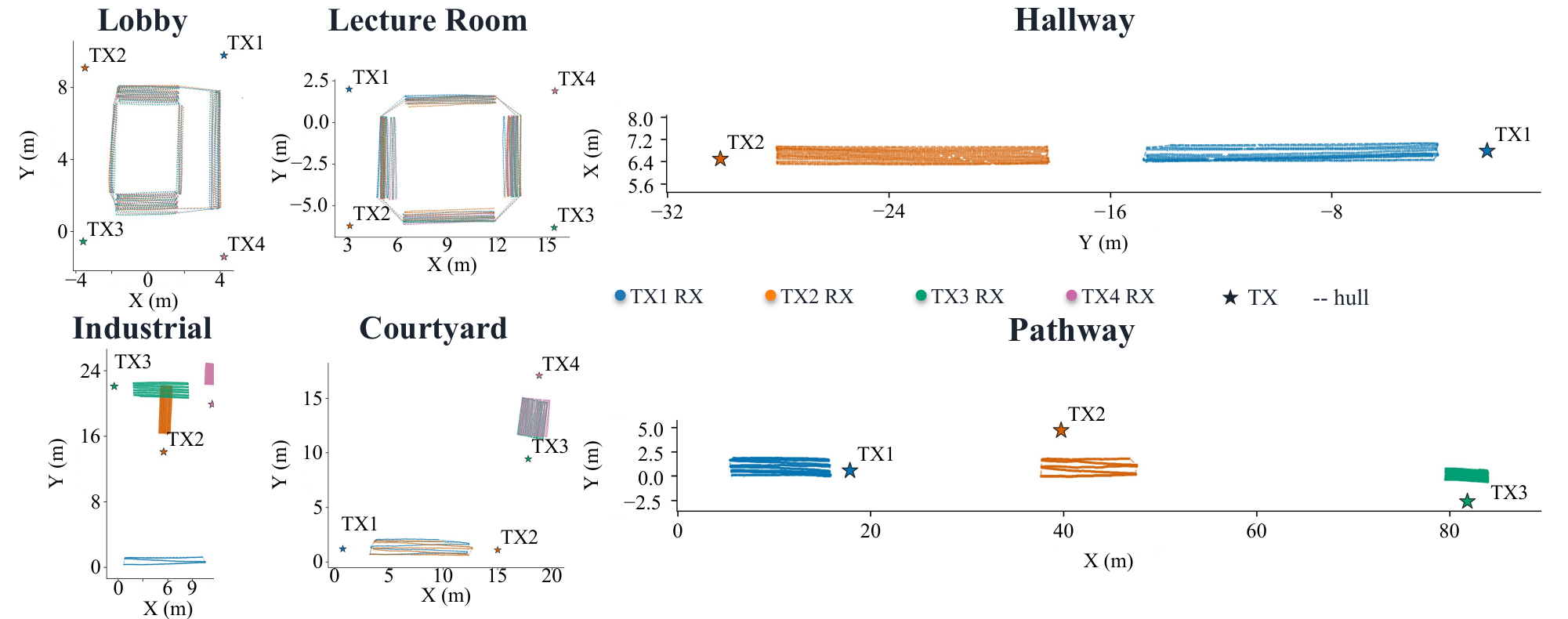}
  \caption{\textbf{RX and TX locations in the six 28.5\,GHz scenes.}}
  \label{fig:app_sampling_all}
\end{figure*}

\subsection{Scenes and Representation}\label{app:contents_dataset_scenes_and_multimodal_assets}
Our dataset covers six diverse environments, including four indoor scenes (Lobby, Hallway, Lecture Room, and Industrial) and two outdoor scenes (Courtyard and Pathway), as shown in Fig.~\ref{fig:app_scene_assets_all}. These scenes span substantially different spatial scales, geometries, and propagation conditions. Indoor environments contain dense structural boundaries, corridors, furniture, and clutter that create rich reflection and multipath effects, whereas the outdoor scenes provide larger open areas with buildings, vegetation, and longer propagation distances. Together, the six scenes provide a broad range of representative conditions for evaluating RF reconstruction across different environments.

We provide two complementary scene representations. \textbf{(1) Mesh representation for ray tracing.} Starting from the LiDAR point clouds, we manually reconstruct the geometry of major objects and assemble them into Blender scenes. The resulting meshes can be exported to a Sionna-compatible format for ray-tracing simulation. We also manually assign an RF material to each modeled object using the corresponding International Telecommunication Union (ITU) material categories, providing a geometry- and material-aware baseline for physics-based ray tracing. Five scenes have refined Blender meshes for the reported ray-tracing evaluation. Industrial has measured scan geometry and an Area~1 rendering for illustration (Fig.~\ref{fig:app_scene_assets_all}). \textbf{(2) 3DGS representation.} Following Sec.~\ref{sec:rgb_gaussian_setup}, we construct visual 3DGS~\cite{kerbl2023gaussians} priors from posed RGB views rendered from the reconstructed meshes. For Industrial, we instead use captured panoramic images with COLMAP~\cite{schoenberger2016sfm}. The resulting visual 3DGS representation provides a geometry prior for initializing learning-based RF rendering methods. Figure~\ref{fig:app_scene_assets_all} shows the RGB observations, LiDAR scan overviews, colored scan meshes, and Blender renderings across the six scenes.

\begin{figure*}[!t]
  \centering
  \includegraphics[width=\textwidth]{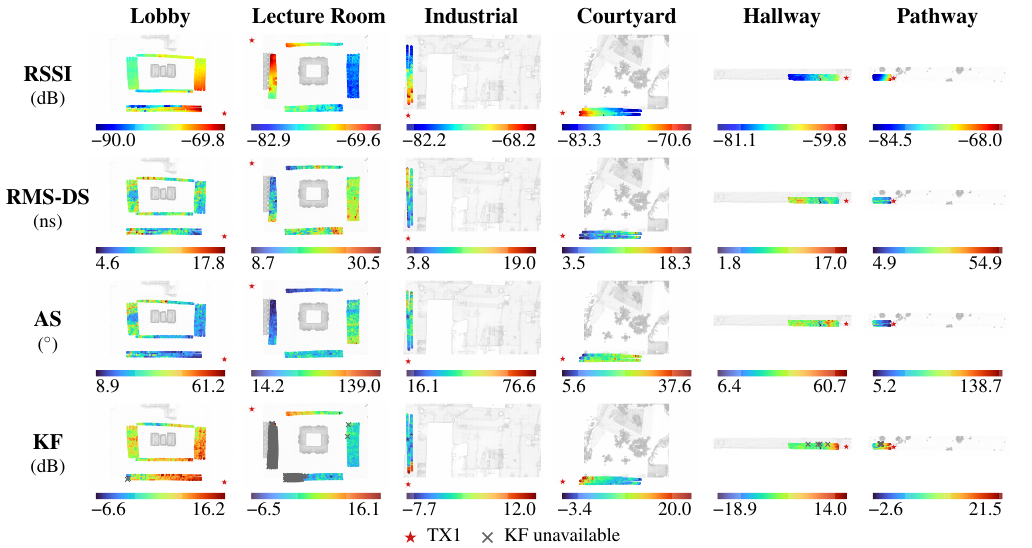}
  \caption{\textbf{Channel properties at 28.5\,GHz TX1 measurement locations.} Color ranges vary by scene and property.}
  \label{fig:app_tx1_properties}
  \label{fig:app_tx1_rssi}
  \label{fig:app_tx1_k}
\end{figure*}

\begin{figure*}[t!]
  \centering
  \includegraphics[width=\textwidth]{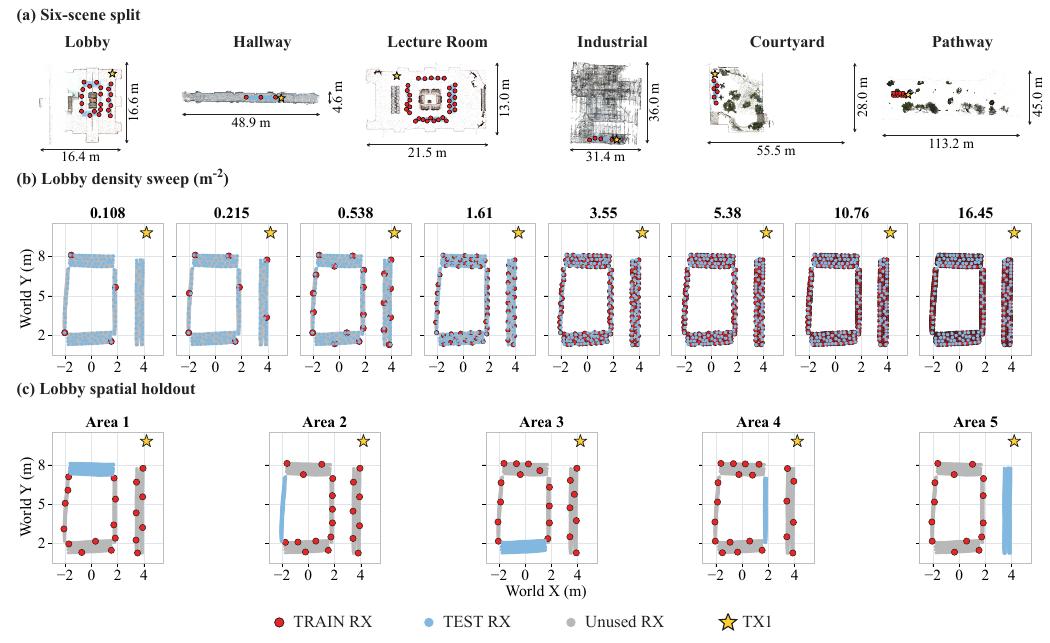}
  \caption{\textbf{Train/test sampling layouts at 28.5\,GHz.} (a) Six-scene TX1 splits. (b) Nested Lobby training sets. (c) Five spatial-holdout folds. Arrows mark scan extents; scene scales and orientations differ.}
  \label{fig:app_sampling_design}
  \label{archive:fig:scene_sampling_train}
  \label{fig:split_low}
  \label{fig:split_high}
\end{figure*}
\subsection{Spatial Sampling and Data Splits}
\label{app:contents_train_test_spatial_distributions}
\label{app:spatial_sampling}
NIST densely sampled RX locations throughout the accessible regions of each scene. In open environments, the receiver is moved along dense trajectories covering the available floor or ground area, while in corridor-like environments such as Hallway, measurements densely follow the accessible corridor. This acquisition strategy provides fine-grained spatial measurements across each environment, as illustrated in Fig.~\ref{fig:app_sampling_all}. We define the sampling density as
\begin{equation}
d_{\mathrm{RX}}=
\frac{N}{\operatorname{area}(\operatorname{conv}(\mathcal X))}
\quad \mathrm{m}^{-2},
\end{equation}
where $N$ is the number of eligible RX acquisitions in a scene--TX domain and $\operatorname{conv}(\mathcal X)$ is the planar convex hull of their coordinates. Across the 28.5\,GHz scene--TX domains, the native density ranges from 19.6\,m$^{-2}$ to 182.7\,m$^{-2}$, providing a dense measurement pool for controlled subsampling. Table~\ref{tab:app_band_inventory} summarizes the scene scale and native sampling density.
Table~\ref{tab:scene_properties_current} summarizes the training/test counts, spatial coverage, and channel statistics for the six-scene TX1 comparison.

\begin{figure}[!t]
  \centering
  \includegraphics[width=\linewidth]{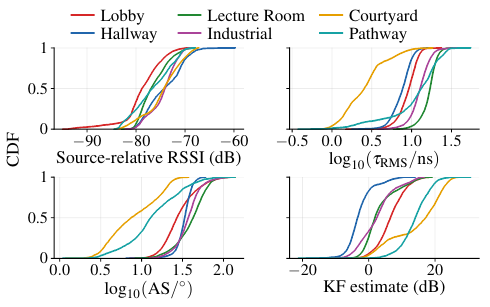}
  \caption{\textbf{Measured channel-property distributions across the six scenes.} CDF: cumulative distribution function.}
  \label{fig:app_physical_cdf}
\end{figure}

We construct benchmark train/test splits by subsampling these dense measurements. The default split samples training RXs across the measured region while keeping a fixed set of locations for testing, as shown in Fig.~\ref{fig:app_sampling_design}(a). To study the effect of RF measurement density, we further construct nested training subsets of increasing density while keeping the test locations fixed (Fig.~\ref{fig:app_sampling_design}(b)). We also evaluate spatial generalization using five Lobby holdout folds, where one spatial region is reserved for testing and RF measurements from the remaining regions are used for training (Fig.~\ref{fig:app_sampling_design}(c)). We weight the five holdout folds equally when averaging their scores.

\begin{table}[t!]
\centering
\caption{\textbf{RF sampling and channel properties for TX1 at 28.5\,GHz.}}
\label{tab:scene_properties_current}
\footnotesize\setlength{\tabcolsep}{1.25pt}\renewcommand{\arraystretch}{1.04}
\begin{tabular*}{\linewidth}{@{\extracolsep{\fill}}lrrrrrr@{}}\toprule
Scene & \shortstack{train/\\test} & \shortstack{RX $\Delta x{\times}\Delta y$\\(m$\times$m)} & \shortstack{$d_{\rm near}$ (m)\\p50/p90} & \shortstack{MPC\\med.} & \shortstack{RMS-DS\\(ns)} & \shortstack{Az.\ AS\\($^\circ$)} \\ \midrule
Lobby & 21/162 & 6.01$\times$6.84 & 0.49/0.78 & 49 & 9.66 & 22.30 \\
Hallway & 3/212 & 0.65$\times$10.61 & 1.33/2.37 & 131 & 8.18 & 32.25 \\
Lecture Room & 32/304 & 8.59$\times$7.63 & 0.36/0.53 & 98 & 18.00 & 42.62 \\
Industrial & 4/67 & 9.90$\times$0.91 & 0.93/2.08 & 113 & 8.48 & 36.07 \\
Courtyard & 6/98 & 9.06$\times$1.40 & 0.82/1.26 & 44 & 6.70 & 19.58 \\
Pathway & 10/186 & 10.40$\times$1.85 & 0.73/1.13 & 47 & 18.05 & 26.10 \\
\bottomrule\end{tabular*}
\end{table}

\subsection{Measured Channel Properties}
\label{app:dataset_complexity}
\label{app:channel_property_source_processing}

We characterize each measured channel using four complementary properties derived from its detected MPCs. Each MPC records the parameters of an individual propagation path, including its delay, arrival direction, and path loss. For path $\ell$, the measured path loss $L_\ell$ in dB describes the attenuation of that path, which we convert to the corresponding linear power gain as
$P_\ell=10^{-L_\ell/10}.$
Using these per-path powers together with their delays and arrival directions, we compute four channel properties that characterize received strength, temporal dispersion, angular dispersion, and dominant-path strength.
\noindent\textbf{(1) RSSI.} Here, RSSI is computed from the summed path gains and reported on a source-relative dB scale:
\begin{equation}
\mathrm{RSSI}=10\log_{10}\!\left(\sum_\ell P_\ell\right).
\label{eq:scalar_rssi_source_ar}
\end{equation}

\noindent\textbf{(2) RMS delay spread (RMS-DS)} measures the temporal dispersion of the received paths~\cite{itur2021p1407},
\begin{equation}
\bar{\tau}=\frac{\sum_\ell P_\ell\tau_\ell}{\sum_\ell P_\ell},
\qquad
\tau_{\mathrm{RMS}}=
\sqrt{\frac{\sum_\ell P_\ell(\tau_\ell-\bar{\tau})^2}{\sum_\ell P_\ell}},
\label{eq:mpc_rms_delay_spread}
\end{equation}
where $\tau_\ell$ is the delay of path $\ell$ and $\bar{\tau}$ is the power-weighted mean delay. 

\noindent\textbf{(3) Angular spread (AS)} measures the dispersion of received power over arrival azimuth,
\begin{equation}
\mathrm{AS}=\frac{180}{\pi}
\sqrt{-2\ln\left|
\frac{\sum_\ell P_\ell e^{j\phi_\ell}}{\sum_\ell P_\ell}
\right|},
\label{eq:mpc_asa}
\end{equation}
where $\phi_\ell$ is the arrival azimuth in radians and $j$ is the imaginary unit. 

\noindent\textbf{(4) K-factor (KF)} measures the dominance of a screened early direct-path candidate $c$ over the remaining multipath power,
\begin{equation}
\mathrm{KF}=10\log_{10}\!\left(
\frac{P_c}{\sum_\ell P_\ell-P_c}
\right),
\label{eq:mpc_k_factor}
\end{equation}
where $P_c$ is the power of the selected early path. Because measurement and orientation errors can cause an early MPC to deviate from the expected TX--RX geometric direction, we discard samples for which no unique geometrically consistent early path can be identified. Table~\ref{tab:scene_kf_statistics} reports the resulting KF retention rates: overall, 95.1\,\% of the 19\,987 acquisitions with nonempty 28.5\,GHz MPC records retain valid KF labels, with five of the six scenes exceeding 94\,\% coverage. Together, these metrics describe received strength, temporal dispersion, angular dispersion, and dominant-path strength, respectively.

\noindent\textbf{Within-scene spatial variation.}
Figure~\ref{fig:app_tx1_properties} shows that these properties have substantially different spatial structures even within the same environment. RSSI generally exhibits a comparatively smooth large-scale spatial trend, making nearby measurements relatively informative for interpolation. In contrast, RMS-DS and AS can change sharply over short distances as individual reflected paths appear, disappear, or change strength. KF can likewise vary abruptly when the early path changes from dominant to comparable with the surrounding multipath. These localized variations and outliers make delay spread, angular spread, and KF substantially harder to infer using simple spatial interpolation alone. Gray crosses in Fig.~\ref{fig:app_tx1_properties} indicate locations where a unique early-path candidate cannot be identified for KF, while the other channel properties remain available.

\noindent\textbf{Cross-scene variation.}
The channel distributions also differ substantially across environments (Fig.~\ref{fig:app_physical_cdf}). Indoor scenes generally exhibit richer multipath and weaker early-path dominance: Hallway has the largest median number of detected MPCs (132) and a negative median KF of $-3.38$\,dB, while Lecture Room has the largest median RMS-DS (17.05\,ns) and AS ($42.65^\circ$). Importantly, more detected paths do not necessarily imply larger dispersion: Hallway contains more MPCs than Lecture Room but has both lower RMS-DS and lower AS. The outdoor scenes exhibit a different propagation regime. Courtyard and Pathway have fewer median MPCs (36 and 39), smaller angular spreads ($7.42^\circ$ and $12.92^\circ$), and substantially larger KFs (17.19\,dB and 14.06\,dB), indicating stronger dominance by a small number of paths. At the same time, Pathway retains a relatively large RMS-DS of 13.20\,ns, showing that temporal and angular dispersion capture different aspects of multipath complexity. These differences provide diverse channel conditions for evaluating whether RF reconstruction methods generalize beyond a single propagation regime.

\begin{table*}[!t]
\centering
\caption{\textbf{KF statistics at 28.5\,GHz.} Median, first quartile (Q1), third quartile (Q3), and interquartile range (IQR) are in dB.}
\label{tab:scene_kf_statistics}
\scriptsize\setlength{\tabcolsep}{1.5pt}\renewcommand{\arraystretch}{1.02}
\begin{minipage}[t]{0.49\textwidth}
\begin{tabular*}{\linewidth}{@{\extracolsep{\fill}}llrrrrrr@{}}\toprule
Scene & TX & Median & Q1 & Q3 & IQR & \shortstack{Valid/\\eligible} & \shortstack{Cov.\\(\%)} \\
\midrule
\textbf{Lobby} & \textbf{All} & \textbf{6.54} & \textbf{3.93} & \textbf{9.51} & \textbf{5.59} & \textbf{3190/3231} & \textbf{98.7} \\
 & TX1 & 7.78 & 5.63 & 10.16 & 4.53 & 809/811 & 99.8 \\
 & TX2 & 7.61 & 5.50 & 10.54 & 5.04 & 802/802 & 100.0 \\
 & TX3 & 5.31 & 2.68 & 8.37 & 5.70 & 772/811 & 95.2 \\
 & TX4 & 4.87 & 2.85 & 7.81 & 4.96 & 807/807 & 100.0 \\
\addlinespace[0.75pt]
\textbf{Hallway} & \textbf{All} & \textbf{\boldmath$-3.38$} & \textbf{\boldmath$-5.10$} & \textbf{\boldmath$-1.13$} & \textbf{3.98} & \textbf{2180/2184} & \textbf{99.8} \\
 & TX1 & $-4.51$ & $-6.05$ & $-1.20$ & 4.85 & 1054/1058 & 99.6 \\
 & TX2 & $-2.73$ & $-3.97$ & $-1.10$ & 2.87 & 1126/1126 & 100.0 \\
\addlinespace[0.75pt]
\textbf{Lecture Room} & \textbf{All} & \textbf{1.86} & \textbf{\boldmath$-0.13$} & \textbf{5.44} & \textbf{5.58} & \textbf{5626/6491} & \textbf{86.7} \\
 & TX1 & 0.73 & $-0.60$ & 2.62 & 3.22 & 964/1521 & 63.4 \\
 & TX2 & 2.23 & $-0.56$ & 9.14 & 9.70 & 1392/1700 & 81.9 \\
 & TX3 & 2.01 & 0.21 & 5.07 & 4.86 & 1634/1634 & 100.0 \\
 & TX4 & 2.24 & 0.35 & 6.02 & 5.67 & 1636/1636 & 100.0 \\
\bottomrule\end{tabular*}
\end{minipage}\hfill
\begin{minipage}[t]{0.49\textwidth}
\begin{tabular*}{\linewidth}{@{\extracolsep{\fill}}llrrrrrr@{}}\toprule
Scene & TX & Median & Q1 & Q3 & IQR & \shortstack{Valid/\\eligible} & \shortstack{Cov.\\(\%)} \\
\midrule
\textbf{Industrial} & \textbf{All} & \textbf{2.43} & \textbf{\boldmath$-1.56$} & \textbf{5.27} & \textbf{6.83} & \textbf{3105/3105} & \textbf{100.0} \\
 & TX1 & $-2.44$ & $-3.72$ & $-0.85$ & 2.87 & 336/336 & 100.0 \\
 & TX2 & $-1.11$ & $-3.86$ & 6.49 & 10.34 & 1004/1004 & 100.0 \\
 & TX3 & 3.68 & 1.66 & 6.14 & 4.48 & 991/991 & 100.0 \\
 & TX4 & 3.26 & 1.76 & 4.69 & 2.93 & 774/774 & 100.0 \\
\addlinespace[0.75pt]
\textbf{Courtyard} & \textbf{All} & \textbf{17.19} & \textbf{7.05} & \textbf{20.96} & \textbf{13.92} & \textbf{2902/2905} & \textbf{99.9} \\
 & TX1 & 4.65 & 2.65 & 6.62 & 3.97 & 492/492 & 100.0 \\
 & TX2 & 2.90 & 0.60 & 8.41 & 7.81 & 492/495 & 99.4 \\
 & TX3 & 20.56 & 17.79 & 22.84 & 5.05 & 959/959 & 100.0 \\
 & TX4 & 19.15 & 16.07 & 21.46 & 5.39 & 959/959 & 100.0 \\
\addlinespace[0.75pt]
\textbf{Pathway} & \textbf{All} & \textbf{14.06} & \textbf{11.25} & \textbf{17.03} & \textbf{5.78} & \textbf{1997/2071} & \textbf{96.4} \\
 & TX1 & 11.71 & 9.00 & 14.36 & 5.36 & 920/931 & 98.8 \\
 & TX2 & 17.78 & 14.47 & 19.67 & 5.19 & 527/560 & 94.1 \\
 & TX3 & 14.67 & 13.26 & 16.01 & 2.75 & 550/580 & 94.8 \\
\bottomrule\end{tabular*}
\end{minipage}
\end{table*}

\subsection{Spatial Variation of Reference Spectra}
\label{app:reference_spectrum_variation}

We additionally quantify how different the spatial-spectrum targets are at nearby RX locations. For two 28.5\,GHz $8\times8$ measured-array spectra in the same scene and TX, let $G_i(\omega)$ be the spectrum at RX $i$ in dB, $M_{ij}$ the common valid directions, and $\Omega_k$ the solid angle of grid cell $k$. Their angular mean absolute difference is
\begin{equation}
V_{ij}=\frac{\sum_{k\in M_{ij}}\Omega_k
\lvert G_i(\omega_k)-G_j(\omega_k)\rvert}
{\sum_{k\in M_{ij}}\Omega_k}.
\label{eq:scene_spatial_variability}
\end{equation}
Let $\boldsymbol{x}_i$ denote the position of RX $i$. At separation $d$, we report the median $V_{ij}$ over unordered pairs satisfying $\lvert\|\boldsymbol{x}_i-\boldsymbol{x}_j\|_2-d\rvert\le0.1$\,m, for $d=0.5$\,m, 1\,m, and 2\,m. Empty distance bins or empty common support give missing results. We use a shared 0.5$^\circ$ world azimuth/elevation grid with exact cell solid angles. Each direction is assigned once to the board facing it most directly and sampled at the nearest original pixel. The original background processing and dB scale are preserved without per-RX normalization.


\begin{figure}[!tp]
\centering
\IfFileExists{figure_labels_nist/spatial_rf_variability.pdf}{%
\includegraphics[width=\linewidth]{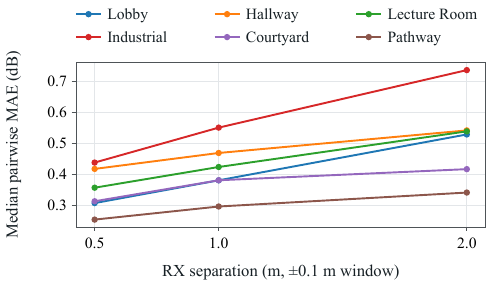}%
}{\fbox{\parbox[c][4cm][c]{0.95\linewidth}{\centering Measured spatial RF variability: full-catalog results.}}}

\caption{\textbf{Spatial variation of measured-array reference spectra for TX1 across six scenes.}}

\label{fig:scene_spatial_variability}
\end{figure}

Figure~\ref{fig:scene_spatial_variability} compares TX1 measurements across all six scenes. Median spectral difference increases with RX separation in each scene. At 2\,m, it ranges from 0.342\,dB in Pathway to 0.737\,dB in Industrial. These descriptive comparisons retain the measured background and finite angular resolution; pairs sharing an RX are not independent.

\section{Method Implementation}
\label{app:method_representation_details}

We use the released implementations of the benchmark methods and retain their original designs wherever possible. We first describe how we connect these implementations to our measurements and initialize their models. We then explain the changes needed to prevent training failures in WRF-GS and the simulation settings used for Sionna RT.

\subsection{General Implementation Details}
For NeRF$^2$~\cite{zhao2023nerf2}, we use its original renderer and loss calculation, adapting the data inputs to our measured spatial spectra. Although the model takes the transmitter position as an input, we train a separate model for each transmitter. For RF-3DGS~\cite{zhang2025rf3dgs}, we first train the Gaussians on RGB images to reconstruct the scene, then learn their radio appearance from RF measurements. The RF stage retains the RGB checkpoint's Adam state while keeping Gaussian centers and rotations fixed. For GSRF~\cite{yang2025gsrf}, we adapt the data interface so that it predicts the measured spectra from the corresponding receiver positions and viewing directions. We initialize its Gaussians on a regular $16\times16\times16$ grid spanning the training receiver and transmitter positions, extending the grid by 1\,m on each side. Similarly, we connect WRF-GS~\cite{wen2025wrfgs} to our measurements by sampling its rendered output at the measured arrival directions, and initialize it with 20\,000 random Gaussians. However, its original pruning routine can remove all Gaussians during training on our datasets. The following subsection explains how we adjust this routine to allow training to complete. For the 28.5\,GHz Lobby TX1 RF-3DGS spectrum run, targets are linearly encoded over $[-100,-40]$\,dB, and predictions are decoded to dB without clipping.

\noindent\textbf{RSSI prediction.} We train separate received-power models using the measured RSSI labels. NN uses the RSSI of the nearest training receiver. NeRF$^2$ retains its neural-field representation, integrates the complex response along each ray at the measurement frequency, and sums the ray powers over arrival directions. GSRF converts its traced complex responses to power, while RF-3DGS and WRF-GS use solid-angle-weighted power readouts from their renderers. The resulting powers are converted to dB and trained against the RSSI labels using squared error; RF-3DGS keeps Gaussian centers and rotations fixed. These readouts learn received power directly rather than integrating the predicted MVDR spectrum. For Sionna RT, we sum simulated path powers and fit one additive dB offset using the median prediction residual over each setting's full training set. This offset is fixed during testing.

\subsection{WRF-GS Adaptation}
\label{app:wrfgs_adaptation}
We found that the original WRF-GS pruning strategy can prevent stable convergence on our RF datasets. In particular, its size-, screen-size-, and opacity-based pruning can remove a large fraction of the Gaussian representation, and in some settings eliminate the representation entirely. We therefore adapt the pruning stage by disabling these three pruning criteria after densification, while retaining the original cloning, splitting, split-parent replacement, and opacity-reset operations. This modification allows WRF-GS to complete training reliably on our benchmark while preserving its original Gaussian densification mechanism. We use this adapted configuration for all reported WRF-GS results unless otherwise specified.

\begin{figure}[t]
\centering
\includegraphics[width=\linewidth]{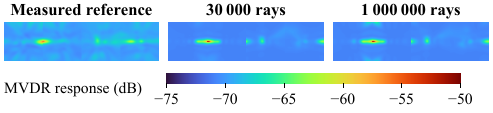}

\caption{\textbf{Impact of the number of traced rays at 28.5\,GHz.} Measured reference and Sionna RT predictions for the same held-out Lobby RX.}
\label{fig:sionna_ray_budget}
\end{figure}

\subsection{Sionna RT Adaptation and Calibration}
\label{app:config_sionna}
\noindent\textbf{Forward simulation.}
We use Sionna RT~\cite{hoydis2023sionna} to simulate propagation paths for each TX--RX pair and convert the resulting paths into RF images using the same processing pipeline as the measurements. Unless otherwise specified, we launch 30\,000 rays per source and set the maximum interaction depth to three. We enable direct paths and specular reflection, and include diffuse reflection except in the matched high-frequency runs. Diffraction and refraction are disabled. We suppress nonphysical transmission through scene surfaces by assigning sufficient material thickness. At 28.5\,GHz, the simulated paths are first converted into virtual array responses and then processed with MVDR to match the measured-array representation; at 60.5\,GHz and 83.5\,GHz, we directly construct the corresponding virtual-array spectra from the simulated paths. For the Lobby comparison in Fig.~\ref{fig:sionna_ray_budget}, both simulations used the 28.5\,GHz carrier of the measured reference. We fitted the calibration on the training RXs with 1\,000\,000 rays per source, then held it fixed when evaluating 30\,000 and 1\,000\,000 rays per source on the same 162 held-out RXs. The two budgets gave MAE values of 0.559\,dB and 0.563\,dB and PCE values of $0.715^\circ$ and $0.681^\circ$, respectively. A separate fixed-configuration check at 60.5\,GHz finds spectrum differences above the chosen agreement criterion on the training data, indicating residual sensitivity to ray sampling. The corresponding test control uses 1\,000\,000 rays.

\noindent\textbf{Calibration.}
We calibrate each spectrum setting on its full training RX set with fixed antenna settings. For measured-array runs, bounded multistart Powell fits shared gain and noise before and after a search over material-class parameters. Single-band 60.5\,GHz runs use interval branch-and-bound for covariance gain with fixed noise and a separate material search. Both use mean absolute error in dB at 64 fixed pixels per board. Material candidates vary permittivity, conductivity, scattering strength, and backscattering shape. Matched high-frequency runs retain nominal materials and take the median of per-view gain roots that zero the median pixel residual. The fitted parameters are shared across RXs within each experimental setting and frozen at test time.

\section{Evaluation Metrics and Protocols}
\label{app:contents_benchmark_protocols_and_metrics}
\label{app:contents_benchmark_tasks_and_metric_definitions}

This section provides the detailed evaluation definitions used for the benchmark results in the main paper. Within each comparison, all methods share the same scene, frequency band, TX, RX aperture, and train/test RX locations, while their required visual and geometric inputs remain method-specific.

\subsection{Spatial-Spectrum Evaluation Metrics}
\label{app:image_metric_protocol}
\label{app:reported_metric_protocol}

For test RX $j$, the reference spectrum $S_j(\omega)$ and prediction $\widehat S_j(\omega)$ are evaluated on the same panorama grid $\Omega_j$. The four array views are ordered according to their physical orientations and evaluated on the processed dB scale defined in Sec.~\ref{app:contents_rf_image_construction_beamforming}, without per-image normalization. Each metric is first computed for an individual RX and then averaged equally across the test RXs. Unless otherwise specified, spatial-spectrum evaluation uses the $8\times8$ aperture.

\begin{figure}[t]
\centering
\includegraphics[width=\linewidth]{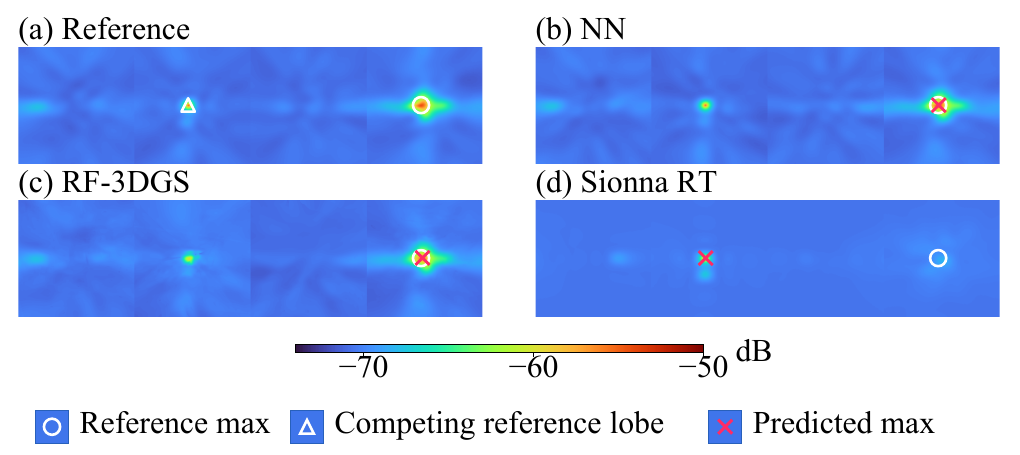}
\caption{\textbf{Measured and predicted peaks in Pathway.} Differences in peak strength can change which arrival is strongest, even when a corresponding predicted peak remains near the strongest measured arrival.}
\label{archive:fig:pathway_peak_switch}
\end{figure}

\noindent\textbf{(1) PCE.}
PCE evaluates whether the prediction recovers the dominant measured arrival direction. Let $G_j$ denote the set of directions attaining the reference maximum, and let $\widehat{\mathcal P}_j$ denote the retained local maxima in the predicted spectrum. We detect predicted peaks independently within each array view using a $9\times9$ local-maximum window and retain peaks whose values exceed the median of the full predicted panorama by more than $1$\,dB. Reference and predicted peak locations are mapped to unit vectors in the common world coordinate frame. For reference direction $\boldsymbol{u}$ and predicted direction $\boldsymbol{v}$, their angular separation is
\begin{equation}
\theta(\boldsymbol{u},\boldsymbol{v})
=
\frac{180}{\pi}
\arccos(\boldsymbol{u}^\top\boldsymbol{v}).
\label{eq:app_pce_angle}
\end{equation}
The PCE for RX $j$ is
\begin{equation}
e_j^{\mathrm{PCE}}
=
\begin{cases}
\displaystyle
\min_{\boldsymbol{u}\in G_j,\,
      \boldsymbol{v}\in\widehat{\mathcal P}_j}
\theta(\boldsymbol{u},\boldsymbol{v}),
&
\widehat{\mathcal P}_j\neq\varnothing,\\[4pt]
180^\circ,
&
\widehat{\mathcal P}_j=\varnothing,
\end{cases}
\end{equation}
and the reported score over $N$ test RXs is
\begin{equation}
\mathrm{PCE}
=
\frac{1}{N}
\sum_{j=1}^{N}
e_j^{\mathrm{PCE}}.
\label{eq:app_pce}
\end{equation}
Thus, lower PCE indicates that at least one strong predicted arrival lies closer to the dominant measured direction. Figure~\ref{archive:fig:pathway_peak_switch} illustrates how changes in peak strength affect the comparison of the strongest arrivals. A small error in their predicted strengths can change which peak is strongest, even when a predicted peak remains close to the strongest measured arrival. PCE accounts for this by finding a corresponding predicted peak rather than requiring it to be the global maximum.

\noindent\textbf{(2) MAE.}
MAE measures full-spectrum amplitude fidelity by averaging the absolute dB error over all panorama pixels:
\begin{equation}
\mathrm{MAE}_j
=
\frac{1}{|\Omega_j|}
\sum_{\omega\in\Omega_j}
\left|
\widehat S_j(\omega)-S_j(\omega)
\right|.
\label{eq:spectrum_db_mae}
\end{equation}
Lower MAE indicates better agreement with the complete directional power distribution.

\noindent\textbf{(3) PSNR.}
We compute PSNR from the mean squared dB error using a fixed $60$\,dB dynamic range:
\begin{equation}
\mathrm{MSE}_{\mathrm{dB},j}
=
\frac{1}{|\Omega_j|}
\sum_{\omega\in\Omega_j}
\left(
\widehat S_j(\omega)-S_j(\omega)
\right)^2,
\end{equation}
\begin{equation}
\mathrm{PSNR}_{\mathrm{RF},j}
=
10\log_{10}
\frac{60^2}
{\mathrm{MSE}_{\mathrm{dB},j}}.
\label{eq:rfview_psnr}
\end{equation}
Higher PSNR indicates better full-spectrum reconstruction. Together, MAE and PSNR measure global spectral fidelity, while PCE separately measures dominant-arrival correspondence.

\subsection{Channel-Property Evaluation Metrics}
\label{sec:channel_descriptors}
\label{app:rf_index_protocol}

We evaluate RSSI, RMS-DS, AS, and KF using the channel-property definitions in Sec.~\ref{app:channel_property_source_processing}. For each property $g$, all compared methods are evaluated on the same set of test RXs with valid reference labels. Let $N_g$ be the number of reference-valid RXs and $\mathcal V_g$ the subset for which a method produces a valid prediction, with $n_g=|\mathcal V_g|$. We report prediction coverage as $n_g/N_g$ and compute
\begin{equation}
\mathrm{MAE}_g
=
\frac{1}{n_g}
\sum_{j\in\mathcal V_g}
\left|
\widehat g_j-g_j
\right|,
\end{equation}
\begin{equation}
\mathrm{RMSE}_g
=
\sqrt{
\frac{1}{n_g}
\sum_{j\in\mathcal V_g}
\left(
\widehat g_j-g_j
\right)^2
}.
\label{eq:channel_property_metrics}
\end{equation}
Errors are reported in dB for RSSI and KF, ns for RMS-DS, and degrees for AS. RSSI and AS are supported by all methods in the main comparison, whereas RMS-DS and KF are evaluated only when the prediction provides the required delay- and path-power information or a corresponding scalar estimate.
\begin{figure*}[t!]
\centering
\includegraphics[width=\textwidth]{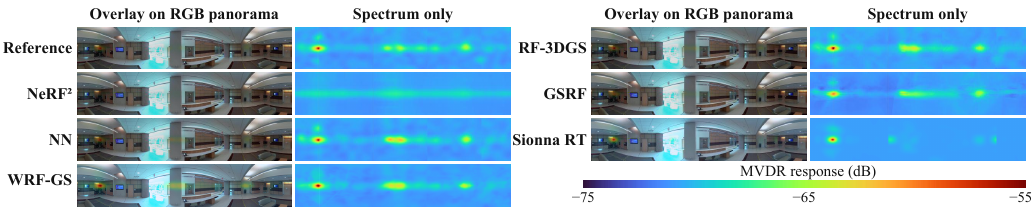}
\caption{\textbf{Spatial-spectrum predictions by different methods in Lobby.} Each method's prediction is compared with the measured spectrum at the same held-out receiver location.}
\label{fig:method_comparison}
\end{figure*}

\noindent\textbf{Spectrum-based AS readout.}
Because several RF rendering methods predict directional spectra without explicitly reconstructing MPCs, we derive AS from the predicted spectrum using a common readout. For valid spectrum pixel $k$, let $S_k$ be its response in dB, $\omega_k$ its solid angle, and $\phi_k$ its world-frame azimuth. We first convert the spectrum to linear power and remove a background estimate given by the tenth percentile $Q_{0.1}$ of the valid linear pixel powers:
\begin{equation}
r_k
=
\max\left\{
10^{S_k/10}-Q_{0.1},
0
\right\}.
\end{equation}
We then retain responses within $10$\,dB of the strongest residual component and weight them by their solid angles,
\begin{equation}
w_k
=
\omega_k r_k\,
\mathbf 1
\left\{
r_k\ge0.1\max_\ell r_\ell
\right\}.
\end{equation}
The resulting weights $w_k$ and azimuths $\phi_k$ are substituted for the MPC powers and arrival angles in the AS definition of Sec.~\ref{app:channel_property_source_processing}. This common readout enables AS evaluation for methods that predict spatial spectra but do not explicitly output individual propagation paths.

\begin{figure*}[t!]
\centering
\includegraphics[width=0.88\textwidth]{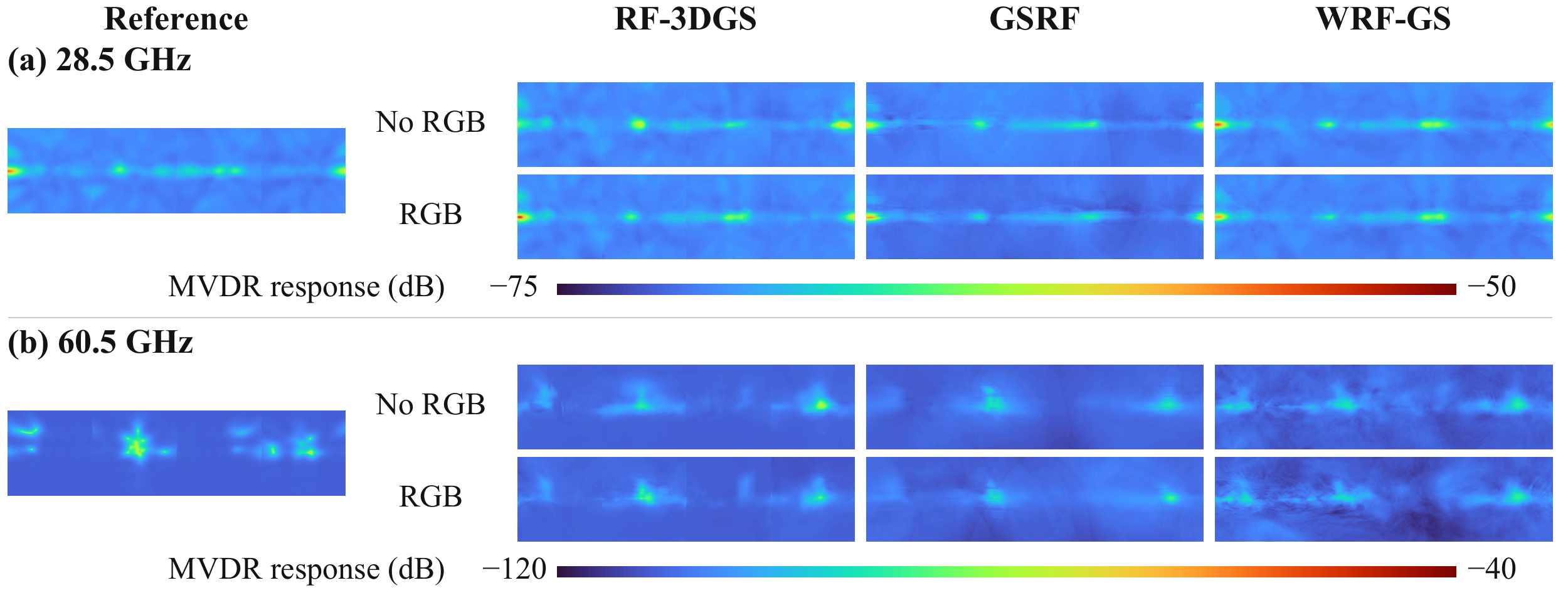}
\caption{\textbf{RGB-prior comparison at held-out Lobby RXs.}}
\label{archive:fig:rgb_prior_ablation}
\end{figure*}

\section{Additional Results and Analysis}
\label{app:additional_results}
\label{app:contents_additional_spatial_spectrum_experiments}

This section provides additional experiments and analyses that complement the main results in Sec.~6. We begin with an overall comparison of measured and predicted spatial spectra at the same receiver location in Lobby (Fig.~\ref{fig:method_comparison}). The Gaussian-based methods reproduce much of the measured directional structure, while Sionna RT misses some secondary responses. These discrepancies may reflect imperfect scene geometry and scattering models, which affect the predicted multipath contributions. We then examine visual initialization, spatial generalization, RF sampling density, channel-property prediction, and array aperture through more detailed comparisons.

\subsection{Effect of Visual Priors}
\label{app:contents_rgb_priors_and_ablation}
\label{app:rgb_prior_ablation}

Gaussian-based RF rendering methods can use visual geometry to initialize their RF representation. Unless otherwise specified, we build visual 3DGS priors from RGB images rendered from the reconstructed meshes. In the main 28.5\,GHz Lobby comparison, RF-3DGS uses RGB initialization, while GSRF and WRF-GS use their default initializations. We investigate three questions: whether visual initialization improves RF reconstruction, how its benefit depends on the number of RGB observations, and whether the source of the RGB images matters.
\begin{table}[t]
\centering\footnotesize
\setlength{\tabcolsep}{2.5pt}
\caption{\textbf{With and without RGB initialization.} PCE is in degrees. MAE and PSNR are in dB. Bold marks the better score in each pair. Scores differ from Sec.~6.2 because these experiments use different training/test splits and a different transmitter.}
\label{archive:tab:rgb_prior_ablation}
\label{archive:tab:rgb_prior_ablation_60ghz}
\begin{tabular*}{\linewidth}{@{\extracolsep{\fill}}llrrr@{}}
\toprule
Method & RGB & PCE$\downarrow$ & MAE$\downarrow$ & PSNR$\uparrow$ \\
\midrule
\multicolumn{5}{@{}l}{28.5\,GHz}\\
RF-3DGS & No & 5.756 & 0.699 & 34.640 \\
  & Yes & \textbf{0.399} & \textbf{0.414} & \textbf{40.578} \\
GSRF & No & 0.508 & 0.748 & 37.092 \\
  & Yes & \textbf{0.439} & \textbf{0.700} & \textbf{37.749} \\
WRF-GS & No & \textbf{0.583} & \textbf{0.343} & \textbf{42.241} \\
  & Yes & 0.797 & 0.352 & 41.987 \\
\midrule
\multicolumn{5}{@{}l}{60.5\,GHz}\\
RF-3DGS & No & 4.321 & 1.192 & 27.494 \\
  & Yes & \textbf{2.835} & \textbf{1.137} & \textbf{28.028} \\
GSRF & No & \textbf{1.655} & 1.776 & 26.629 \\
  & Yes & 2.120 & \textbf{1.599} & \textbf{26.976} \\
WRF-GS & No & \textbf{2.353} & \textbf{1.517} & \textbf{27.153} \\
  & Yes & 2.452 & 1.840 & 26.263 \\
\bottomrule
\end{tabular*}
\end{table}

\noindent\textbf{(1) Benefit of RGB initialization.} We compare RF-3DGS, GSRF, and WRF-GS with and without RGB-derived initialization. As shown in Table~\ref{archive:tab:rgb_prior_ablation}, RF-3DGS improves across all three metrics at both frequencies. The improvement is particularly large at 28.5\,GHz. These results show that RGB initialization particularly benefits the evaluated RF-3DGS training pipeline. In a separate control, changing only the initial Gaussian positions to RGB-derived positions improves mean reconstruction error and peak correspondence, supporting a contribution from initial geometry. The 60.5\,GHz result remains preliminary. However, the benefit is less consistent for the other methods. GSRF improves modestly at 28.5\,GHz, whereas at 60.5\,GHz its MAE decreases but PCE increases. Thus, visual initialization can improve the overall spectrum without improving the predicted dominant-arrival direction for GSRF. WRF-GS shows a different outcome: adding RGB initialization worsens all three metrics in both bands. Figure~\ref{archive:fig:rgb_prior_ablation} compares the predicted spectra with and without RGB initialization. Together, these results show that visual initialization is effective for RF-3DGS, but adding the same source of visual information does not automatically improve other Gaussian-based methods.

\begin{table}[t]
\centering
\caption{\textbf{RF-3DGS under three visual prior initialization conditions at 28.5\,GHz.} }
\label{tab:app_rf3dgs_prior_source}
\scriptsize
\setlength{\tabcolsep}{2.4pt}
\renewcommand{\arraystretch}{1.05}
\begin{tabular*}{\linewidth}{@{\extracolsep{\fill}}llrrr@{}}
\toprule
Scene & Initialization & MAE$\downarrow$ (dB) & PSNR$\uparrow$ (dB) & PCE$\downarrow$ ($^\circ$) \\
\midrule
Lobby & Random & 0.699 & 34.640 & 5.756 \\
 & Rendered RGB & \textbf{0.414} & \textbf{40.578} & \textbf{0.399} \\
 & Captured RGB & 0.550 & 37.553 & 1.882 \\
\addlinespace[1pt]
Hallway & Random & 7.713 & 15.590 & 10.670 \\
 & Rendered RGB & \textbf{1.572} & \textbf{28.981} & \textbf{1.593} \\
 & Captured RGB & 2.433 & 25.275 & 4.699 \\
\addlinespace[1pt]
Lecture Room & Random & 1.148 & 30.627 & 6.943 \\
 & Rendered RGB & \textbf{0.343} & \textbf{41.657} & 0.706 \\
 & Captured RGB & 0.395 & 40.663 & \textbf{0.485} \\
\bottomrule
\end{tabular*}
\end{table}

\begin{table}[t]
\centering\footnotesize
\setlength{\tabcolsep}{3pt}
\caption{\textbf{RF-3DGS reconstruction versus RGB camera budget.} PCE is in degrees.}
\label{archive:tab:lobby_prior_current}
\begin{tabular*}{\linewidth}{@{\extracolsep{\fill}}lrrr@{}}
\toprule
\# Camera Locations & PCE$\downarrow$ & MAE$\downarrow$ (dB) & PSNR$\uparrow$ (dB) \\
\midrule
0   & 6.765 & 0.718 & 34.265 \\
16  & 4.166 & 0.789 & 34.587 \\
32  & 1.457 & 0.488 & 39.143 \\
135 & \textbf{0.766} & \textbf{0.434} & \textbf{40.231} \\
\bottomrule
\end{tabular*}
\end{table}

\begin{table*}[!t]
\centering\scriptsize
\setlength{\tabcolsep}{1pt}\renewcommand{\arraystretch}{1.05}
\caption{\textbf{Results for the five spatial-holdout configurations.} PCE is in degrees. MAE and PSNR are in dB.}
\label{tab:lobby_area_rotation_per_fold}
\begin{tabular*}{\textwidth}{@{\extracolsep{\fill}}l*{5}{rrr}@{}}
\toprule
 & \multicolumn{3}{c}{\textbf{Area 1}}
 & \multicolumn{3}{c}{\textbf{Area 2}}
 & \multicolumn{3}{c}{\textbf{Area 3}}
 & \multicolumn{3}{c}{\textbf{Area 4}}
 & \multicolumn{3}{c}{\textbf{Area 5}} \\
train/test &
\multicolumn{3}{c}{19/223} &
\multicolumn{3}{c}{20/79} &
\multicolumn{3}{c}{20/223} &
\multicolumn{3}{c}{21/79} &
\multicolumn{3}{c}{14/207} \\
\cmidrule(lr){2-4}\cmidrule(lr){5-7}\cmidrule(lr){8-10}
\cmidrule(lr){11-13}\cmidrule(lr){14-16}
Method &
PCE$\downarrow$ & MAE$\downarrow$ & PSNR$\uparrow$ &
PCE$\downarrow$ & MAE$\downarrow$ & PSNR$\uparrow$ &
PCE$\downarrow$ & MAE$\downarrow$ & PSNR$\uparrow$ &
PCE$\downarrow$ & MAE$\downarrow$ & PSNR$\uparrow$ &
PCE$\downarrow$ & MAE$\downarrow$ & PSNR$\uparrow$ \\
\midrule
NN &
15.703 & 1.073 & 32.559 &
2.887 & 0.694 & 34.093 &
29.644 & 0.587 & 35.230 &
7.197 & 0.753 & 34.823 &
9.186 & 0.470 & 36.677 \\
RF-3DGS &
0.953 & 0.955 & 34.358 &
0.670 & 0.762 & 34.802 &
0.329 & 0.608 & 37.026 &
0.345 & 0.989 & 34.140 &
15.528 & 1.361 & 30.780 \\
GSRF &
11.347 & 6.703 & 19.951 &
23.714 & 11.413 & 15.419 &
0.879 & 3.250 & 24.559 &
0.495 & 2.400 & 27.182 &
18.359 & 13.890 & 12.692 \\
WRF-GS &
1.886 & 0.786 & 35.844 &
0.733 & 0.582 & \textbf{38.492} &
1.015 & 0.419 & \textbf{40.021} &
1.919 & \textbf{0.503} & \textbf{39.759} &
1.071 & 0.690 & 36.682 \\
NeRF$^2$ &
\textbf{0.183} & \textbf{0.650} & \textbf{36.908} &
0.314 & 0.446 & 37.645 &
0.361 & \textbf{0.409} & 38.597 &
\textbf{0.320} & 0.608 & 37.556 &
\textbf{1.015} & \textbf{0.455} & \textbf{38.446} \\
Sionna RT &
0.195 & 1.007 & 34.346 &
\textbf{0.155} & \textbf{0.423} & 38.096 &
\textbf{0.167} & 0.418 & 38.042 &
0.548 & 0.515 & 38.991 &
1.517 & 0.562 & 37.534 \\
\bottomrule
\end{tabular*}
\end{table*}

\noindent\textbf{(2) Number of camera locations.} We examine how the amount of visual data affects RF-3DGS by using RGB images from 16, 32, or 135 camera locations in Lobby, together with a baseline without RGB initialization. As shown in Table~\ref{archive:tab:lobby_prior_current}, 16 camera locations reduce PCE from $6.765^\circ$ to $4.166^\circ$, but increase MAE from 0.718\,dB to 0.789\,dB. Thus, limited visual data can help locate the dominant arrival without improving the overall spectrum. With 32 and 135 camera locations, both metrics improve over the no-RGB baseline: PCE decreases to $1.457^\circ$ and $0.766^\circ$, while MAE decreases to 0.488\,dB and 0.434\,dB, respectively. These results, averaged equally across the four Lobby TX settings, reflect changes in camera coverage and the resulting Gaussian representation as more locations are used.

\noindent\textbf{(3) Source of RGB observations.} We compare three ways of initializing RF-3DGS: synthetic RGB images rendered from reconstructed scene meshes with realistic visual appearance, captured panoramic images whose camera poses are estimated using COLMAP, and random Gaussians. The rendered images have known camera poses, whereas the captured images may contain pose-estimation errors that affect the reconstructed visual prior. As shown in Table~\ref{tab:app_rf3dgs_prior_source}, both visual priors improve all three metrics over random initialization in Lobby, Hallway, and Lecture Room. For example, measured panoramas reduce Hallway PCE from $10.670^\circ$ to $4.699^\circ$ and MAE from 7.713\,dB to 2.433\,dB. Mesh-rendered images give lower MAE and higher PSNR in all three scenes. Measured panoramas also achieve lower PCE in Lecture Room ($0.485^\circ$ versus $0.706^\circ$). Real images therefore provide useful initialization without requiring a manually reconstructed mesh scene, and the prior with better overall spectrum accuracy does not always give better peak correspondence.



\subsection{Spatial Generalization}
\label{app:contents_spatial_generalization_and_failure_cases}

\begin{figure}[t]
\centering
\includegraphics[width=\linewidth]{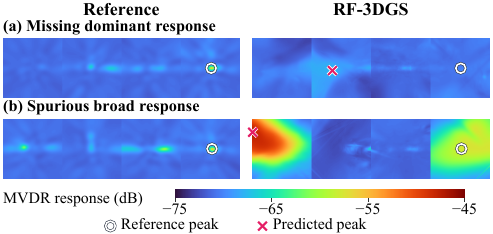}
\caption{\textbf{RF-3DGS predictions in regions excluded from RF training.} Comparison with measured spectra shows (a) an underestimated dominant arrival and (b) a broad response absent from the measurement.}
\label{fig:spatial_holdout_failures}
\end{figure}

We extend the cross-area study in Sec.~6.3 by reporting results for each of the five Lobby holdout regions, with RF measurements from the test region excluded during training. Table~\ref{tab:lobby_area_rotation_per_fold} shows that NeRF$^2$ achieves the lowest PCE in three regions and Sionna RT in the other two, while RF-3DGS varies substantially across regions. Although visual geometry anchors RF-3DGS's Gaussians to scene surfaces, it does not determine their directional RF responses. These responses must be learned from RF measurements; without sufficient observations, they may remain close to initialization or be shaped by observations that only provide weak constraints on the queried direction. This can produce incorrect predictions, such as the false response in Fig.~\ref{fig:spatial_holdout_failures}. The results suggest that the capability of accurate interpolation within sampled regions does not ensure reliable prediction in held-out regions, motivating stronger physical constraints on how signals propagate and reflect for such methods.

\begin{table}[!htbp]
\centering\scriptsize\setlength{\tabcolsep}{1.5pt}
\caption{\textbf{Spatial-spectrum reconstruction versus RX density at 28.5\,GHz.} PCE is in degrees. MAE and PSNR are in dB.}
\label{archive:tab:lobby_density_v1}
\begin{tabular*}{\linewidth}{@{\extracolsep{\fill}}llrrr@{}}
\toprule
Method & Density (m$^{-2}$) & PCE$\downarrow$ & MAE$\downarrow$ & PSNR$\uparrow$ \\
\midrule
NN & 0.108 & 4.652 & 0.551 & 37.103 \\
 & 0.215 & 1.712 & 0.395 & 39.878 \\
 & 0.538 & 1.926 & 0.348 & 41.602 \\
 & 1.610 & 0.849 & 0.273 & 44.225 \\
 & 3.550 & 0.458 & 0.246 & 45.150 \\
 & 5.380 & 0.364 & 0.237 & 45.372 \\
 & 10.760 & 0.266 & 0.234 & 45.607 \\
 & 16.450 & 0.243 & 0.234 & 45.628 \\
\midrule
RF-3DGS & 0.108 & 6.938 & 0.716 & 36.747 \\
 & 0.215 & 2.666 & 0.608 & 37.750 \\
 & 0.538 & 0.399 & 0.414 & 40.578 \\
 & 1.610 & 0.467 & 0.315 & 43.088 \\
 & 3.550 & 0.348 & 0.281 & 43.915 \\
 & 5.380 & 0.424 & 0.272 & 44.151 \\
 & 10.760 & 0.364 & 0.296 & 43.548 \\
 & 16.450 & 0.409 & 0.264 & 44.322 \\
\midrule
NeRF$^2$ & 0.108 & 0.894 & 0.593 & 37.325 \\
 & 0.215 & 0.371 & 0.441 & 38.651 \\
 & 0.538 & 0.447 & 0.414 & 38.994 \\
 & 1.610 & 0.314 & 0.394 & 39.201 \\
 & 3.550 & 0.346 & 0.388 & 39.243 \\
 & 5.380 & 0.562 & 0.379 & 39.443 \\
 & 10.760 & 0.506 & 0.394 & 39.177 \\
 & 16.450 & 0.855 & 0.392 & 39.326 \\
\midrule
Sionna RT & 0.108 & 0.539 & 0.561 & 37.595 \\
 & 0.215 & 0.643 & 0.556 & 37.727 \\
 & 0.538 & 0.681 & 0.563 & 37.429 \\
 & 1.610 & 0.673 & 0.557 & 37.562 \\
 & 3.550 & 0.676 & 0.556 & 37.563 \\
 & 5.380 & 0.673 & 0.557 & 37.575 \\
 & 10.760 & 0.673 & 0.556 & 37.559 \\
 & 16.450 & 0.676 & 0.558 & 37.551 \\
\midrule
GSRF & 0.108 & 16.555 & 14.783 & 13.967 \\
 & 0.538 & 0.508 & 0.748 & 37.092 \\
 & 16.450 & 0.321 & 0.735 & 37.000 \\
\midrule
WRF-GS & 0.108 & 1.693 & 0.791 & 35.342 \\
 & 0.538 & 0.583 & 0.343 & 42.241 \\
 & 16.450 & 1.424 & 0.315 & 42.722 \\
\bottomrule

\end{tabular*}
\end{table}

\begin{table}[!htbp]
\centering
\caption{\textbf{Spatial-spectrum reconstruction versus RX density at 60.5\,GHz.} PCE is in degrees. MAE and PSNR are in dB. $^\dagger$ marks a Sionna RT calibration that reached the $-20$\,dB gain bound.}
\label{archive:tab:lobby60_density_current}
\scriptsize\setlength{\tabcolsep}{1.5pt}\renewcommand{\arraystretch}{1.04}
\begin{tabular*}{\linewidth}{@{\extracolsep{\fill}}llrrr@{}}
\toprule
Density (m$^{-2}$) & Method & PCE$\downarrow$ & MAE$\downarrow$ & PSNR$\uparrow$ \\
\midrule
0.108 & NN & 3.573 & 1.339 & 25.687 \\
 & RF-3DGS & 2.953 & 2.973 & 22.652 \\
 & Sionna RT & 4.901 & 1.558 & 24.699 \\
0.215 & NN & 3.404 & 1.301 & 25.903 \\
 & RF-3DGS & 2.504 & 1.852 & 24.945 \\
 & Sionna RT$^\dagger$ & 4.667 & 1.568 & 24.966 \\
0.538 & NN & 2.760 & 1.227 & 26.328 \\
 & RF-3DGS & 2.717 & 1.442 & 26.436 \\
 & Sionna RT$^\dagger$ & 4.606 & 1.549 & 24.970 \\
1.61 & NN & 2.308 & 1.193 & 26.576 \\
 & RF-3DGS & 2.601 & 1.175 & 27.714 \\
 & Sionna RT$^\dagger$ & 4.622 & 1.556 & 24.977 \\
3.55 & NN & 1.998 & 1.152 & 26.859 \\
 & RF-3DGS & 2.835 & 1.137 & 28.028 \\
 & Sionna RT$^\dagger$ & 4.764 & 1.528 & 24.987 \\
5.38 & NN & 1.972 & 1.138 & 26.922 \\
 & RF-3DGS & 2.468 & 1.115 & 28.079 \\
 & Sionna RT$^\dagger$ & 4.764 & 1.528 & 24.987 \\
\bottomrule
\end{tabular*}
\end{table}

\begin{table}[t]
\centering
\caption{\textbf{RSSI versus RX density at 60.5\,GHz.} Entries are MAE / RMSE in dB.}
\label{archive:tab:rssi_density_60ghz}
\footnotesize
\setlength{\tabcolsep}{2.5pt}
\renewcommand{\arraystretch}{1.03}
\begin{tabular*}{\linewidth}{@{\extracolsep{\fill}}lrrr@{}}
\toprule
Density (m$^{-2}$) & NN & RF-3DGS & Sionna RT \\
\midrule
0.108 & 1.681 / 2.246 & 1.928 / 2.845 & 2.045 / 2.830 \\
0.215 & 1.408 / 2.250 & 1.526 / 2.200 & 2.080 / 2.854 \\
0.538 & 0.956 / 1.404 & 1.171 / 1.763 & 2.051 / 2.839 \\
1.61 & 0.836 / 1.303 & 0.894 / 1.346 & 2.045 / 2.828 \\
3.55 & 0.785 / 1.231 & 0.876 / 1.401 & 2.066 / 2.794 \\
5.38 & 0.784 / 1.427 & 0.815 / 1.391 & 2.080 / 2.854 \\
\bottomrule

\end{tabular*}
\end{table}

\subsection{Sensitivity to RF Sampling Density}
\label{app:contents_sampling_density}

We extend the sampling-density experiments in the main text to examine how prediction accuracy changes as more RF measurements become available, keeping the test receivers and array aperture fixed. \textbf{Spatial-spectrum prediction.} At 28.5\,GHz, Table~\ref{archive:tab:lobby_density_v1} shows that NN continues to improve as sampling becomes denser, while RF-3DGS and NeRF$^2$ obtain most of their gains at the lower sampling densities. At 60.5\,GHz, additional measurements reduce RF-3DGS's MAE more strongly than NN's, narrowing the reconstruction gap (Table~\ref{archive:tab:lobby60_density_current}). NN also improves in PCE across the reported 60.5\,GHz densities, while Sionna RT changes little. \textbf{RSSI prediction.} Table~\ref{archive:tab:rssi_density_60ghz} shows a similar benefit from denser measurements for NN and RF-3DGS. NN achieves the lowest MAE at every reported density, while RF-3DGS becomes increasingly competitive as more measurements are available. Together, these results show that additional RF measurements improve both spatial-spectrum and received-power prediction, with the largest gains often occurring when moving beyond very sparse sampling. They also show that nearby measured samples remain a strong basis for prediction.

\subsection{Channel-Property Prediction}
\label{app:contents_additional_channel_property_experiments}
Section~6.5 evaluates channel-property prediction primarily at 28.5\,GHz. Here we extend the evaluation to additional frequency bands to examine whether the method rankings and observations in the main experiment also hold in other measurement settings. We compare RSSI prediction at 28.5\,GHz and 60.5\,GHz and RMS delay-spread prediction across 28.5\,GHz, 60.5\,GHz, and 83.5\,GHz. Methods are fitted and evaluated separately within each band.

\noindent\textbf{RSSI prediction across frequencies.} We extend the RSSI evaluation in Sec.~6.5 to 60.5\,GHz. At 28.5\,GHz, RF-3DGS achieves the lowest RMSE of 2.018\,dB, followed by NeRF$^2$ at 2.133\,dB, both improving on NN at 2.835\,dB. At 60.5\,GHz, however, NN achieves the lowest RMSE of 1.231\,dB, with NeRF$^2$ and RF-3DGS close behind at 1.344\,dB and 1.401\,dB. The comparison shows that the benefit of learning a received-power field depends on the measurement setting: learned models improve on nearby measurements in the main 28.5\,GHz experiment, whereas nearest-neighbor transfer is already competitive at 60.5\,GHz. Sionna RT has higher error than NN and the successful learned methods in both settings, indicating that its simulated power distribution remains less accurate despite calibration on the training measurements. 

\begin{table}[t]
\centering
\caption{\textbf{RSSI prediction across frequency bands.} Entries are RMSE in dB. F denotes a failed training run; --- denotes an unreported result.}
\label{tab:rssi_methods_60ghz}
\footnotesize
\setlength{\tabcolsep}{4pt}
\renewcommand{\arraystretch}{1.05}
\begin{tabular*}{\linewidth}{@{\extracolsep{\fill}}lrr@{}}
\toprule
Method & 28.5\,GHz$\downarrow$ & 60.5\,GHz$\downarrow$ \\
\midrule
NN & 2.835 & \textbf{1.231} \\
RF-3DGS & \textbf{2.018} & 1.401 \\
GSRF & 2.593 & F \\
WRF-GS & 2.348 & --- \\
NeRF$^2$ & 2.133 & 1.344 \\
Sionna RT & 3.180 & 2.794 \\
\bottomrule
\end{tabular*}
\end{table}

\begin{table}[t]
\centering
\caption{\textbf{RMS delay-spread prediction across frequency bands.} RMSE is in ns. Both methods use the same test receivers within each setting.}
\label{tab:app_rms_ds_settings}
\footnotesize
\setlength{\tabcolsep}{3pt}
\renewcommand{\arraystretch}{1.05}
\begin{tabular*}{\linewidth}{@{\extracolsep{\fill}}llrrr@{}}
\toprule
Setting & Method & MAE$\downarrow$ (ns) & RMSE$\downarrow$ (ns) & RX \\
\midrule
28.5\,GHz & NN & \textbf{1.933} & \textbf{2.504} & 162 \\
 & Sionna RT & 2.067 & 2.709 & 162 \\
\addlinespace[2pt]
60.5\,GHz & NN & \textbf{1.506} & \textbf{2.174} & 217 \\
 & Sionna RT & 2.493 & 3.438 & 217 \\
\addlinespace[2pt]
83.5\,GHz & NN & \textbf{1.558} & \textbf{2.048} & 25 \\
 & Sionna RT & 2.363 & 3.072 & 25 \\
\bottomrule
\end{tabular*}
\end{table}

\begin{table*}[t]
\centering
\caption{\textbf{Effect of array size at 28.5\,GHz.} PCE is in degrees. MAE and PSNR are in dB.}
\label{archive:tab:lobby_array_current}
\small
\setlength{\tabcolsep}{3pt}
\renewcommand{\arraystretch}{1.05}
\begin{tabular*}{\textwidth}{@{\extracolsep{\fill}}lrrrrrrrrr@{}}
\toprule
 & \multicolumn{3}{c}{$4\times4$}
 & \multicolumn{3}{c}{$6\times6$}
 & \multicolumn{3}{c}{$8\times8$} \\
\cmidrule(lr){2-4}\cmidrule(lr){5-7}\cmidrule(l){8-10}
Method &
PCE$\downarrow$ & MAE$\downarrow$ & PSNR$\uparrow$ &
PCE$\downarrow$ & MAE$\downarrow$ & PSNR$\uparrow$ &
PCE$\downarrow$ & MAE$\downarrow$ & PSNR$\uparrow$ \\
\midrule
NN & 1.556 & 0.425 & 40.635 & 1.704 & 0.364 & 41.350 & 1.926 & 0.348 & 41.602 \\
RF-3DGS & 1.257 & 0.534 & 38.893 & 0.831 & 0.421 & 40.590 & 0.399 & 0.414 & 40.578 \\
NeRF$^2$ & 0.406 & 0.532 & 37.078 & 0.363 & 0.444 & 38.466 & 0.447 & 0.414 & 38.994 \\
GSRF & 0.708 & 1.181 & 33.418 & 0.415 & 0.762 & 36.591 & 0.508 & 0.748 & 37.092 \\
Sionna RT & 0.550 & 0.757 & 36.017 & 0.924 & 0.602 & 37.083 & 0.681 & 0.563 & 37.429 \\
\bottomrule
\end{tabular*}
\end{table*}

\begin{table*}[t]
\centering
\caption{\textbf{Effect of array size at 60.5\,GHz.} PCE is in degrees. MAE and PSNR are in dB. $^\dagger$ marks a Sionna RT calibration that reached the $-20$\,dB gain bound.}
\label{archive:tab:lobby60_array_current}
\small
\setlength{\tabcolsep}{3pt}
\renewcommand{\arraystretch}{1.05}
\begin{tabular*}{\textwidth}{@{\extracolsep{\fill}}lrrrrrrrrr@{}}
\toprule
 & \multicolumn{3}{c}{$4\times4$}
 & \multicolumn{3}{c}{$6\times6$}
 & \multicolumn{3}{c}{$8\times8$} \\
\cmidrule(lr){2-4}\cmidrule(lr){5-7}\cmidrule(l){8-10}
Method &
PCE$\downarrow$ & MAE$\downarrow$ & PSNR$\uparrow$ &
PCE$\downarrow$ & MAE$\downarrow$ & PSNR$\uparrow$ &
PCE$\downarrow$ & MAE$\downarrow$ & PSNR$\uparrow$ \\
\midrule
NN & 2.283 & 2.020 & 25.279 & 2.146 & 1.495 & 26.006 & 1.998 & 1.152 & 26.859 \\
RF-3DGS & 2.456 & 1.928 & 26.198 & 2.617 & 1.443 & 27.146 & 2.835 & 1.137 & 28.028 \\
NeRF$^2$ & 0.890 & 2.076 & 25.785 & 1.638 & 1.886 & 25.560 & 5.040 & 1.561 & 26.349 \\
GSRF & 1.707 & 2.299 & 25.441 & 1.713 & 1.982 & 25.798 & 1.655 & 1.776 & 26.629 \\
Sionna RT & 4.967 & 3.138 & 22.244 & 4.820 & 2.168 & 23.472 & 4.764 & 1.528$^\dagger$ & 24.987 \\
\bottomrule
\end{tabular*}
\end{table*}

\noindent\textbf{Delay-spread prediction across frequencies.} Table~\ref{tab:app_rms_ds_settings} extends the main delay-spread comparison to 60.5\,GHz and 83.5\,GHz. NN outperforms Sionna RT in all three settings, with RMSEs of 2.504\,ns versus 2.709\,ns at 28.5\,GHz, 2.174\,ns versus 3.438\,ns at 60.5\,GHz, and 2.048\,ns versus 3.072\,ns at 83.5\,GHz. Simply using the delay spread measured at the nearest training sample is therefore more accurate than computing it from simulated propagation paths. This suggests that, at the evaluated sampling densities, nearby measurements already contain useful information about the delay spread at the test locations. Although individual paths can change with receiver position, their aggregate delay spread can remain similar enough for NN to provide an effective prediction. Sionna RT must instead recover both the path delays and their relative powers, and errors in either can make its prediction less accurate than using a nearby measurement.

\subsection{Sensitivity to Array Aperture}
\label{app:contents_array_size}
We examine how receiver-array size affects spatial-spectrum prediction by comparing $4\times4$, $6\times6$, and $8\times8$ arrays at the same RF measurement locations and with the same visual priors. At 28.5\,GHz, we recompute the spectra using the measured signals from each subarray. At 60.5\,GHz, we generate the corresponding virtual-array responses from the same measured MPCs. Each method is trained and evaluated against the spectrum produced by the selected array.

\noindent\textbf{Spectrum reconstruction.} Tables~\ref{archive:tab:lobby_array_current} and~\ref{archive:tab:lobby60_array_current} show that increasing the array size reduces MAE for every evaluated method in both bands. For example, RF-3DGS MAE decreases from 0.534\,dB to 0.414\,dB at 28.5\,GHz and from 1.928\,dB to 1.137\,dB at 60.5\,GHz. A larger array produces narrower angular responses, so these results compare reconstruction of spectra with different peak widths rather than increasingly accurate predictions of one fixed spectrum.

\noindent\textbf{Arrival-direction prediction.} Lower MAE does not always imply closer correspondence to the aperture-specific reference peaks. At 28.5\,GHz, a larger array improves peak correspondence for RF-3DGS, whereas NN shows worse PCE despite lower reconstruction error. At 60.5\,GHz, NeRF$^2$ likewise reconstructs the overall spectrum more accurately while its PCE increases. These results show that reconstruction error and peak correspondence respond differently to changes in array size across methods and measurement settings. Increasing the aperture also changes the reference peaks used by PCE. In the additional NeRF$^2$ comparison with a fixed strongest-MPC reference, the largest array yields a lower mean angular error relative to that direction than the smallest array, despite worse aperture-specific PCE. The reference and peak-selection rules differ, so the two trends describe different aspects of directional prediction.

\subsection{Training and Inference Efficiency}
\label{app:training_inference}
We supplement the inference-speed comparison in Sec.~6.7 with measured training-update and inference times for Lobby TX1 at 28.5\,GHz. The setting uses 21 training RXs and 162 test RXs. GPU methods run individually on one NVIDIA RTX A6000, while NN runs on the central processing unit (CPU). Each inference produces four $800\times800$ spatial-spectrum views for one RX and returns the results to CPU memory. We average ten inference calls after two warm-up calls, excluding model loading and disk I/O. Sionna RT traces 1\,000\,000 rays per source with a maximum interaction depth of three and includes path-to-spectrum processing in its inference time.

\begin{table}[!htbp]
\centering
\caption{\textbf{Training-update and inference times in Lobby.} Training times measure one optimizer update using each method's native training batch and resolution. Inference times measure four $800\times800$ views per RX. A dash indicates that no comparable optimizer update is measured.}
\label{tab:app_training_inference}
\footnotesize
\setlength{\tabcolsep}{4pt}
\begin{tabular*}{\linewidth}{@{\extracolsep{\fill}}lrr@{}}
\toprule
Method & Update (ms) & Inference per RX (s) \\
\midrule
NN & --- & 0.0011 \\
NeRF$^2$ & 217.64 & 28.320 \\
RF-3DGS & 25.92 & 0.0269 \\
GSRF & 29.99 & 2.155 \\
WRF-GS & 17.96 & 0.0240 \\
Sionna RT & --- & 10.765 \\
\bottomrule
\end{tabular*}
\end{table}

Training-update times average 30 updates from checkpoints trained for 20\,000 updates, after Gaussian densification. Each method retains its native training batch and resolution, so these measurements describe update cost rather than total training time. Visual reconstruction and Sionna calibration are excluded. As shown in Table~\ref{tab:app_training_inference}, RF-3DGS and WRF-GS generate a complete RX spectrum in approximately 24\,ms to 27\,ms, compared with 2.16\,s for GSRF, 10.76\,s for Sionna RT, and 28.32\,s for NeRF$^2$. NN is fastest because it retrieves an existing measured spectrum. The substantial difference between GSRF and the two splatting methods also shows that a Gaussian representation alone does not determine rendering speed.

\section{Future Directions}\label{app:contents_future_directions}

Current methods can accurately reconstruct spatial signal structure within well-sampled sites. However, extending this capability to larger or sparsely-sampled environments remains challenging: dense RF acquisition becomes increasingly impractical. A central direction is therefore to develop reusable scene representations that adapt across operating conditions with limited new measurements. Within the same environment, a reconstructed radio field should support transfer across frequencies and hardware configurations, such as adapting knowledge acquired with Wi-Fi devices to a 5G deployment or from sub-6\,GHz bands to mmWave bands. This requires accounting for frequency-dependent propagation and device-specific antenna responses while retaining reusable information about scene geometry and materials. 

Similarly, moving the transmitter or changing its beamforming pattern changes how the environment is illuminated and which propagation paths contribute to the received signal. Future models could explicitly condition on transmitter position, orientation, and radiation pattern, allowing these changes to be evaluated without reconstructing the entire scene for every configuration. Beyond adaptation within a site, densely measured datasets spanning multiple environments could support the learning of transferable material and propagation priors. A promising direction is to associate observed RF interactions with surfaces and material properties, then use visual or geometric priors to identify corresponding structures in a new environment. Such knowledge could initialize reconstruction and constrain plausible propagation behavior when only sparse RF measurements are available. Combining these priors with efficient adaptation and informative measurement selection could reduce both acquisition and optimization costs, moving RF reconstruction toward rapid deployment in previously unseen environments.


{\small
\begin{thebibliography}{57}
\providecommand{\natexlab}[1]{#1}
\providecommand{\url}[1]{\texttt{#1}}
\expandafter\ifx\csname urlstyle\endcsname\relax
  \providecommand{\doi}[1]{doi: #1}\else
  \providecommand{\doi}{doi: \begingroup \urlstyle{rm}\Url}\fi

\bibitem[{3GPP}(2023)]{etsi2023nrfr2}
{3GPP}.
\newblock {3GPP TS 38.101-2}: {NR}; user equipment radio transmission and
  reception; part 2: Range 2 standalone.
\newblock Technical Report ETSI TS 138 101-2 V17.11.0, European
  Telecommunications Standards Institute, 2023.

\bibitem[{3GPP}(2024)]{3gpp2024channel}
{3GPP}.
\newblock Study on channel model for frequencies from 0.5 to 100 {GHz}.
\newblock Technical Report 38.901, 3rd Generation Partnership Project, 2024.
\newblock Version 18.0.0, Release 18.

\bibitem[Alkhateeb et~al.(2018)Alkhateeb, Alex, Varkey, Li, Qu, and
  Tujkovic]{alkhateeb2018beamforming}
Ahmed Alkhateeb, Sam Alex, Paul Varkey, Ying Li, Qi Qu, and Djordje Tujkovic.
\newblock Deep learning coordinated beamforming for highly-mobile millimeter
  wave systems.
\newblock \emph{IEEE Access}, 6:\penalty0 37328--37348, 2018.

\bibitem[An et~al.(2026)An, Shangguan, Kaewell, Pietraski, Senic, Gentile,
  Golmie, and Jamieson]{an2026taming}
Zhenlin An, Longfei Shangguan, John Kaewell, Philip Pietraski, Jelena Senic,
  Camillo Gentile, Nada Golmie, and Kyle Jamieson.
\newblock Taming vision priors for data efficient {mmWave} channel modeling.
\newblock \emph{arXiv preprint arXiv:2603.13383}, 2026.

\bibitem[Barron et~al.(2023)Barron, Mildenhall, Verbin, Srinivasan, and
  Hedman]{barron2023zipnerf}
Jonathan~T. Barron, Ben Mildenhall, Dor Verbin, Pratul~P. Srinivasan, and Peter
  Hedman.
\newblock {Zip-NeRF}: Anti-aliased grid-based neural radiance fields.
\newblock In \emph{Proceedings of the IEEE/CVF International Conference on
  Computer Vision}, pages 19697--19705, 2023.

\bibitem[Blandino et~al.(2026)Blandino, Senic, Caromi, Berweger, Bodi, Gentile,
  and Golmie]{blandino2026semantic}
Steve Blandino, Jelena Senic, Raied Caromi, Samuel Berweger, Anuraag Bodi,
  Camillo Gentile, and Nada Golmie.
\newblock Semantically annotated multimodal dataset for {RF} interpretation and
  prediction.
\newblock \emph{arXiv preprint arXiv:2604.01433}, 2026.
\newblock NeurIPS 2025 AI for Science Workshop.

\bibitem[{Blender Foundation}()]{blender}
{Blender Foundation}.
\newblock {Blender}.
\newblock \url{https://www.blender.org/}.
\newblock Accessed October 13, 2026.

\bibitem[Bodi et~al.(2024)Bodi, Berweger, Caromi, Bang, Senic, and
  Gentile]{bodi2024segmentation}
Anuraag Bodi, Samuel Berweger, Raied Caromi, Jihoon Bang, Jelena Senic, and
  Camillo Gentile.
\newblock {AI}-based environment segmentation using a context-aware channel
  sounder.
\newblock In \emph{2024 18th European Conference on Antennas and Propagation
  (EuCAP)}, 2024.

\bibitem[Bodi et~al.(2025)Bodi, Bang, Varshney, Berweger, Lai, Senic, Chuang,
  and Gentile]{bodi2025digitaltwin}
Anuraag Bodi, Jihoon Bang, Neeraj Varshney, Samuel Berweger, Chiehping Lai,
  Jelena Senic, Jack Chuang, and Camillo Gentile.
\newblock Digital-twin-assisted clustering of radio frequency multipath
  components.
\newblock \emph{IEEE Antennas and Wireless Propagation Letters}, 24\penalty0
  (11):\penalty0 3851--3855, 2025.

\bibitem[Bu et~al.(2026)Bu, Yu, Chen, Wen, Zhang, and Pal]{bu2026snrft}
Yinyan Bu, Jiajie Yu, Xingyu Chen, Bo Wen, Xinyu Zhang, and Piya Pal.
\newblock Stochastic neural ray tracing for radio frequency channel modeling.
\newblock In \emph{Proceedings of the 43rd International Conference on Machine
  Learning (ICML)}, pages 10166--10183. PMLR, 2026.

\bibitem[Capon(1969)]{capon1969spectrum}
Jack Capon.
\newblock High-resolution frequency-wavenumber spectrum analysis.
\newblock \emph{Proceedings of the IEEE}, 57\penalty0 (8):\penalty0 1408--1418,
  1969.

\bibitem[Caudill et~al.(2021)Caudill, Chuang, Jun, Gentile, and
  Golmie]{caudill2021sounder}
Derek Caudill, Jack Chuang, Sung~Yun Jun, Camillo Gentile, and Nada Golmie.
\newblock Real-time {mmWave} channel sounding through switched beamforming with
  {3-D} dual-polarized phased-array antennas.
\newblock \emph{IEEE Transactions on Microwave Theory and Techniques}, 2021.

\bibitem[Chaves-Villota and Viteri-Mera(2023)]{chaves2023deeprem}
Andrea Chaves-Villota and Carlos~A. Viteri-Mera.
\newblock {DeepREM}: Deep-learning-based radio environment map estimation from
  sparse measurements.
\newblock \emph{IEEE Access}, 11:\penalty0 48697--48714, 2023.

\bibitem[Chen et~al.(2024)Chen, Feng, Sun, Qian, and Zhang]{chen2024rfcanvas}
Xingyu Chen, Zihao Feng, Ke Sun, Kun Qian, and Xinyu Zhang.
\newblock {RFCanvas}: Modeling {RF} channel by fusing visual priors and
  few-shot {RF} measurements.
\newblock In \emph{Proceedings of the 22nd ACM Conference on Embedded Networked
  Sensor Systems (SenSys)}, pages 464--477. ACM, 2024.

\bibitem[Chen et~al.(2025{\natexlab{a}})Chen, Feng, Qian, and
  Zhang]{chen2025rfscape}
Xingyu Chen, Zihao Feng, Kun Qian, and Xinyu Zhang.
\newblock Radio frequency ray tracing with neural object representation for
  enhanced {RF} modeling.
\newblock In \emph{Proceedings of the IEEE/CVF Conference on Computer Vision
  and Pattern Recognition (CVPR)}, pages 21339--21348, 2025{\natexlab{a}}.

\bibitem[Chen et~al.(2026)Chen, Zhang, Zheng, Fang, Li, Lu, and
  Li]{chen2026rfdt}
Xingyu Chen, Xinyu Zhang, Kai Zheng, Xinmin Fang, Tzu-Mao Li, Chris~Xiaoxuan
  Lu, and Zhengxiong Li.
\newblock Physically accurate differentiable inverse rendering for radio
  frequency digital twin.
\newblock In \emph{Proceedings of the 32nd Annual International Conference on
  Mobile Computing and Networking (MobiCom)}. ACM, 2026.

\bibitem[Chen et~al.(2025{\natexlab{b}})Chen, Xu, Zheng, Zhuang, Pollefeys,
  Geiger, Cham, and Cai]{chen2024mvsplat}
Yuedong Chen, Haofei Xu, Chuanxia Zheng, Bohan Zhuang, Marc Pollefeys, Andreas
  Geiger, Tat-Jen Cham, and Jianfei Cai.
\newblock {MVSplat}: Efficient {3D} gaussian splatting from sparse multi-view
  images.
\newblock In \emph{Computer Vision -- ECCV 2024}, pages 370--386. Springer,
  2025{\natexlab{b}}.

\bibitem[{DeepSense 6G Team}()]{deepsense6gv2v}
{DeepSense 6G Team}.
\newblock {DeepSense-V2V}: Scenarios 36--39: Vehicle-to-vehicle multimodal
  sensing.
\newblock Official dataset scenario documentation.
\newblock Accessed October 2026.

\bibitem[Euchner et~al.(2023)Euchner, Stephan, Gauger, and ten
  Brink]{euchner2023dcxx}
Florian Euchner, Phillip Stephan, Marc Gauger, and Stephan ten Brink.
\newblock {CSI} dataset dichasus-dcxx: Institute hallway with known {3D} model,
  distributed antennas.
\newblock DaRUS research dataset, 2023.

\bibitem[Euchner et~al.(2024)Euchner, Stephan, Gauger, and ten
  Brink]{euchner2024adxx}
Florian Euchner, Phillip Stephan, Marc Gauger, and Stephan ten Brink.
\newblock {CSI} dataset dichasus-adxx: {ARENA2036}: Distributed setup in
  industrial environment at 3.4 {GHz}.
\newblock DaRUS research dataset, 2024.

\bibitem[{Federal Communications Commission}(2024)]{fcc2024eband}
{Federal Communications Commission}.
\newblock Modernizing and expanding access to the 70/80/90 {GHz} bands: Report
  and order and further notice of proposed rulemaking.
\newblock Technical Report FCC 24-16, Federal Communications Commission, 2024.

\bibitem[Fleury et~al.(1999)Fleury, Tschudin, Heddergott, Dahlhaus, and
  Pedersen]{fleury1999channel}
Bernard~H. Fleury, Martin Tschudin, Ralf Heddergott, Dirk Dahlhaus, and
  Klaus~Ingeman Pedersen.
\newblock Channel parameter estimation in mobile radio environments using the
  {SAGE} algorithm.
\newblock \emph{IEEE Journal on Selected Areas in Communications}, 17\penalty0
  (3):\penalty0 434--450, 1999.

\bibitem[Gentile et~al.(2016)Gentile, Senic, Papazian, Choi, and
  Remley]{gentile2016hotspot}
Camillo Gentile, Jelena Senic, Peter~B. Papazian, Jae-Kark Choi, and
  Catherine~A. Remley.
\newblock Pathloss models for indoor hotspot deployment at 83.5 {GHz}.
\newblock In \emph{2016 IEEE Global Communications Conference (GLOBECOM)},
  2016.

\bibitem[Gentile et~al.(2024)Gentile, Senic, Bodi, Berweger, Caromi, and
  Golmie]{gentile2024contextaware}
Camillo Gentile, Jelena Senic, Anuraag Bodi, Samuel Berweger, Raied Caromi, and
  Nada Golmie.
\newblock Context-aware channel sounder for {AI}-assisted radio-frequency
  channel modeling.
\newblock In \emph{2024 18th European Conference on Antennas and Propagation
  (EuCAP)}, 2024.

\bibitem[Guven et~al.(2022)Guven, Jamroz, Chuang, Gentile, Horansky, Remley,
  Williams, Quimby, Weiss, and Leonhardt]{guven2022frequency}
Damla Guven, Benjamin~F. Jamroz, Jack Chuang, Camillo Gentile, Robert~D.
  Horansky, Kate~A. Remley, Dylan~F. Williams, Jeanne~T. Quimby, Alec~J. Weiss,
  and Rodney Leonhardt.
\newblock Methodology for measuring the frequency dependence of multipath
  channels across the millimeter-wave spectrum.
\newblock \emph{IEEE Open Journal of Antennas and Propagation}, 3:\penalty0
  461--474, 2022.

\bibitem[Hannan et~al.(2025)Hannan, Crisafulli, Giammello, and
  Sorbello]{hannan2025doaerrors}
Mohammad~Abdul Hannan, Ottavio Crisafulli, Giuseppe Giammello, and Gino
  Sorbello.
\newblock On the error metrics used for direction of arrival estimation.
\newblock \emph{Sensors}, 25\penalty0 (8):\penalty0 2358, 2025.

\bibitem[Hoydis et~al.(2023)Hoydis, A{\"\i}t~Aoudia, Cammerer, Nimier-David,
  Binder, Marcus, and Keller]{hoydis2023sionna}
Jakob Hoydis, Fay{\c{c}}al A{\"\i}t~Aoudia, Sebastian Cammerer, Merlin
  Nimier-David, Nikolaus Binder, Guillermo Marcus, and Alexander Keller.
\newblock {Sionna RT}: Differentiable ray tracing for radio propagation
  modeling.
\newblock In \emph{IEEE Globecom Workshops}, pages 317--321, 2023.

\bibitem[Hoydis et~al.(2024)Hoydis, A{\"\i}t~Aoudia, Cammerer, Euchner,
  Nimier-David, ten Brink, and Keller]{hoydis2023calibration}
Jakob Hoydis, Fay{\c{c}}al A{\"\i}t~Aoudia, Sebastian Cammerer, Florian
  Euchner, Merlin Nimier-David, Stephan ten Brink, and Alexander Keller.
\newblock Learning radio environments by differentiable ray tracing.
\newblock \emph{IEEE Transactions on Machine Learning in Communications and
  Networking}, 2:\penalty0 1527--1539, 2024.

\bibitem[Huang et~al.(2026)Huang, Wang, Cheng, Wang, Sun, and
  Yin]{huang2026map2aps}
Junxi Huang, Xiucheng Wang, Nan Cheng, Kailong Wang, Ruijin Sun, and Zhisheng
  Yin.
\newblock {Map2APS}: A physically grounded benchmark for direct angle power
  spectrum prediction from urban geometry, 2026.

\bibitem[Huang et~al.(2024)Huang, Miller, Prabhakara, Jin, Laroia, Kolter, and
  Rowe]{huang2024dart}
Tianshu Huang, John Miller, Akarsh Prabhakara, Tao Jin, Tarana Laroia, Zico
  Kolter, and Anthony Rowe.
\newblock {DART}: Implicit doppler tomography for radar novel view synthesis.
\newblock In \emph{Proceedings of the IEEE/CVF Conference on Computer Vision
  and Pattern Recognition (CVPR)}, pages 24118--24129, 2024.

\bibitem[{IEEE}(2012)]{ieee2012ad}
{IEEE}.
\newblock {IEEE Std 802.11ad-2012}: Enhancements for very high throughput in
  the 60 ghz band.
\newblock IEEE Standard, 2012.

\bibitem[{ITU-R}(2021)]{itur2021p1407}
{ITU-R}.
\newblock Multipath propagation and parameterization of its characteristics.
\newblock Recommendation ITU-R P.1407-8, International Telecommunication Union,
  2021.

\bibitem[{ITU-R}(2022)]{iturp6762022}
{ITU-R}.
\newblock Recommendation {ITU-R P.676-13}: Attenuation by atmospheric gases and
  related effects.
\newblock Technical report, International Telecommunication Union, 2022.

\bibitem[Jun et~al.(2020)Jun, Caudill, Chuang, Papazian, Bodi, Gentile, Senic,
  and Golmie]{jun2020penetration60}
Sung~Yun Jun, Derek Caudill, Jack Chuang, Peter~B. Papazian, Anuraag Bodi,
  Camillo Gentile, Jelena Senic, and Nada~T. Golmie.
\newblock Penetration loss at 60 {GHz} for indoor-to-indoor and
  outdoor-to-indoor mobile scenarios.
\newblock In \emph{2020 14th European Conference on Antennas and Propagation
  (EuCAP)}, 2020.

\bibitem[Kerbl et~al.(2023)Kerbl, Kopanas, Leimk{\"u}hler, and
  Drettakis]{kerbl2023gaussians}
Bernhard Kerbl, Georgios Kopanas, Thomas Leimk{\"u}hler, and George Drettakis.
\newblock {3D} gaussian splatting for real-time radiance field rendering.
\newblock \emph{ACM Transactions on Graphics}, 42\penalty0 (4), 2023.

\bibitem[Lee et~al.(2023)Lee, Serbetci, Selvam, and Molisch]{lee2023pmnet}
Ju-Hyung Lee, Omer~Gokalp Serbetci, Dheeraj~Panneer Selvam, and Andreas~F.
  Molisch.
\newblock {PMNet}: Robust pathloss map prediction via supervised learning.
\newblock In \emph{2023 IEEE Global Communications Conference (GLOBECOM)},
  pages 4601--4606, 2023.

\bibitem[Levie et~al.(2021)Levie, Yapar, Kutyniok, and
  Caire]{levie2021radiounet}
Ron Levie, Cagkan Yapar, Gitta Kutyniok, and Giuseppe Caire.
\newblock {RadioUNet}: Fast radio map estimation with convolutional neural
  networks.
\newblock \emph{IEEE Transactions on Wireless Communications}, 20\penalty0
  (6):\penalty0 4001--4015, 2021.

\bibitem[Lu et~al.(2024)Lu, Vattheuer, Mirzasoleiman, and
  Abari]{lu2024newrf_icml}
Haofan Lu, Christopher Vattheuer, Baharan Mirzasoleiman, and Omid Abari.
\newblock {NeWRF}: A deep learning framework for wireless radiation field
  reconstruction and channel prediction.
\newblock In \emph{Proceedings of the 41st International Conference on Machine
  Learning}, pages 33147--33159, 2024.

\bibitem[Marin{\v{s}}ek et~al.(2024)Marin{\v{s}}ek, Cai, Zhu, Van~der Perre,
  De~Strycker, and Tufvesson]{marinsek2024xrdata}
Alexander Marin{\v{s}}ek, Xuesong Cai, Meifang Zhu, Liesbet Van~der Perre,
  Lieven De~Strycker, and Fredrik Tufvesson.
\newblock {mmWave} 28 {GHz} {MIMO} channel sounding data collected in a
  conference room.
\newblock Zenodo research dataset, version 2, 2024.

\bibitem[Mi et~al.(2024)Mi, Ai, He, Bodi, Caromi, Wang, Senic, Gentile, and
  Miao]{mi2024measurement}
Hang Mi, Bo Ai, Ruisi He, Anuraag Bodi, Raied Caromi, Jian Wang, Jelena Senic,
  Camillo Gentile, and Yang Miao.
\newblock Measurement-based prediction of {mmWave} channel parameters using
  deep learning and point cloud.
\newblock \emph{IEEE Open Journal of Vehicular Technology}, 5:\penalty0
  1059--1072, 2024.

\bibitem[Mildenhall et~al.(2020)Mildenhall, Srinivasan, Tancik, Barron,
  Ramamoorthi, and Ng]{mildenhall2020nerf}
Ben Mildenhall, Pratul~P. Srinivasan, Matthew Tancik, Jonathan~T. Barron, Ravi
  Ramamoorthi, and Ren Ng.
\newblock {NeRF}: Representing scenes as neural radiance fields for view
  synthesis.
\newblock In \emph{European Conference on Computer Vision (ECCV)}, pages
  405--421, 2020.

\bibitem[M{\"u}ller et~al.(2022)M{\"u}ller, Evans, Schied, and
  Keller]{mueller2022instant}
Thomas M{\"u}ller, Alex Evans, Christoph Schied, and Alexander Keller.
\newblock Instant neural graphics primitives with a multiresolution hash
  encoding.
\newblock \emph{ACM Transactions on Graphics}, 41\penalty0 (4):\penalty0
  102:1--102:15, 2022.

\bibitem[Orekondy et~al.(2023)Orekondy, Kumar, Kadambi, Ye, Soriaga, and
  Behboodi]{orekondy2023winert}
Tribhuvanesh Orekondy, Pratik Kumar, Shreya Kadambi, Hao Ye, Joseph Soriaga,
  and Arash Behboodi.
\newblock {WiNeRT}: Towards neural ray tracing for wireless channel modelling
  and differentiable simulations.
\newblock In \emph{International Conference on Learning Representations}, 2023.

\bibitem[Papazian et~al.(2015)Papazian, Remley, Gentile, and
  Golmie]{papazian2015sounders}
Peter~B. Papazian, Kate~A. Remley, Camillo Gentile, and Nada Golmie.
\newblock Radio channel sounders for modeling mobile communications at 28
  {GHz}, 60 {GHz} and 83 {GHz}.
\newblock In \emph{2015 Global Symposium on Millimeter-Waves (GSMM)}, pages
  1--3, 2015.

\bibitem[Sch{\"o}nberger and Frahm(2016)]{schoenberger2016sfm}
Johannes~Lutz Sch{\"o}nberger and Jan-Michael Frahm.
\newblock Structure-from-motion revisited.
\newblock In \emph{Proceedings of the IEEE Conference on Computer Vision and
  Pattern Recognition}, pages 4104--4113, 2016.

\bibitem[Senic et~al.(2017)Senic, Gentile, Papazian, Remley, and
  Choi]{senic2017eband}
Jelena Senic, Camillo Gentile, Peter~B. Papazian, Catherine~A. Remley, and
  Jae-Kark Choi.
\newblock An analysis of {E}-band path loss and propagation mechanisms in the
  indoor environment.
\newblock \emph{IEEE Transactions on Antennas and Propagation}, 65\penalty0
  (12):\penalty0 6562--6573, 2017.

\bibitem[Shen et~al.(2026)Shen, Zhao, and Wang]{shen2026gaigs}
Jingzhou Shen, Tianya Zhao, and Xuyu Wang.
\newblock A geometric algebra-informed {3DGS} framework for wireless channel
  prediction.
\newblock In \emph{Proceedings of the IEEE/CVF Conference on Computer Vision
  and Pattern Recognition (CVPR)}, pages 4973--4982, 2026.

\bibitem[Sun et~al.(2018)Sun, Papazian, Senic, Gentile, and
  Remley]{sun2018lobby}
Ruoyu Sun, Peter~B. Papazian, Jelena Senic, Camillo Gentile, and Catherine~A.
  Remley.
\newblock Angle- and delay-dispersion characteristics in a hallway and lobby at
  60 {GHz}.
\newblock In \emph{12th European Conference on Antennas and Propagation (EuCAP
  2018)}, 2018.

\bibitem[Wang et~al.(2021)Wang, Wang, Genova, Srinivasan, Zhou, Barron,
  Martin-Brualla, Snavely, and Funkhouser]{wang2021ibrnet}
Qianqian Wang, Zhicheng Wang, Kyle Genova, Pratul Srinivasan, Howard Zhou,
  Jonathan~T. Barron, Ricardo Martin-Brualla, Noah Snavely, and Thomas
  Funkhouser.
\newblock {IBRNet}: Learning multi-view image-based rendering.
\newblock In \emph{Proceedings of the IEEE/CVF Conference on Computer Vision
  and Pattern Recognition}, pages 4690--4699, 2021.

\bibitem[Wang et~al.(2024)Wang, Leroy, Cabon, Chidlovskii, and
  Revaud]{wang2024dust3r}
Shuzhe Wang, Vincent Leroy, Yohann Cabon, Boris Chidlovskii, and Jerome Revaud.
\newblock {DUSt3R}: Geometric {3D} vision made easy.
\newblock In \emph{Proceedings of the IEEE/CVF Conference on Computer Vision
  and Pattern Recognition}, pages 20697--20709, 2024.

\bibitem[Wen et~al.(2025)Wen, Tong, Hu, Lin, and Zhang]{wen2025wrfgs}
Chaozheng Wen, Jingwen Tong, Yingdong Hu, Zehong Lin, and Jun Zhang.
\newblock {WRF-GS}: Wireless radiation field reconstruction with {3D} gaussian
  splatting.
\newblock In \emph{IEEE INFOCOM}, pages 1--10, 2025.

\bibitem[Xing et~al.(2019)Xing, Kanhere, Ju, and Rappaport]{xing2019indoor}
Yunchou Xing, Ojas Kanhere, Shihao Ju, and Theodore~S. Rappaport.
\newblock Indoor wireless channel properties at millimeter wave and
  sub-terahertz frequencies.
\newblock In \emph{2019 IEEE Global Communications Conference (GLOBECOM)},
  2019.

\bibitem[Yang et~al.(2025)Yang, Dong, Ji, Du, and Srivastava]{yang2025gsrf}
Kang Yang, Gaofeng Dong, Sijie Ji, Wan Du, and Mani Srivastava.
\newblock {GSRF}: Complex-valued {3D} gaussian splatting for efficient
  radio-frequency data synthesis.
\newblock In \emph{Advances in Neural Information Processing Systems}, 2025.

\bibitem[Yang et~al.(2026)Yang, Chen, and Du]{yang2026graf}
Kang Yang, Yuning Chen, and Wan Du.
\newblock Generalizable radio-frequency radiance fields for spatial spectrum
  synthesis.
\newblock In \emph{Proceedings of the IEEE/CVF Conference on Computer Vision
  and Pattern Recognition}, pages 12533--12543, 2026.

\bibitem[Zhang et~al.(2026)Zhang, Li, Wang, and Wen]{zhang2026rf4d}
Jiarui Zhang, Zhihao Li, Chong Wang, and Bihan Wen.
\newblock {RF4D}: Neural radar fields for novel view synthesis in outdoor
  dynamic scenes.
\newblock In \emph{Proceedings of the IEEE/CVF Conference on Computer Vision
  and Pattern Recognition (CVPR)}, pages 15387--15397, 2026.

\bibitem[Zhang et~al.(2025)Zhang, Sun, Berweger, Gentile, and
  Hu]{zhang2025rf3dgs}
Lihao Zhang, Haijian Sun, Samuel Berweger, Camillo Gentile, and Rose~Qingyang
  Hu.
\newblock {RF-3DGS}: Wireless channel modeling with radio radiance field and
  {3D} gaussian splatting.
\newblock \emph{arXiv preprint arXiv:2411.19420v3}, 2025.

\bibitem[Zhao et~al.(2023)Zhao, An, Pan, and Yang]{zhao2023nerf2}
Xiaopeng Zhao, Zhenlin An, Qingrui Pan, and Lei Yang.
\newblock {NeRF2}: Neural radio-frequency radiance fields.
\newblock In \emph{Proceedings of the 29th Annual International Conference on
  Mobile Computing and Networking}, pages 1--15, 2023.

\end{thebibliography}
}
\end{document}